\documentclass[11pt,letterpaper]{article}
\usepackage[width=7in,top=.88in,bottom=.88in,headheight=15pt,headsep=16pt,footskip=28pt]{geometry}
\usepackage{amsmath,amssymb,bm,graphicx,booktabs,xcolor,caption,fancyhdr,setspace,placeins,cite}
\definecolor{ink}{HTML}{18354B}
\definecolor{teal}{HTML}{00766F}
\definecolor{link}{HTML}{0058A4}
\usepackage[colorlinks=true,allcolors=link,bookmarksnumbered=true]{hyperref}
\hypersetup{pdfauthor={Wen-de Tian},pdftitle={A Statistical Theory of Conformational Fluctuations and Transport in Nonreciprocal Semiflexible Gaussian Chains},pdfsubject={Nonreciprocal semiflexible Gaussian chains}}
\newenvironment{acknowledgments}{\section*{Acknowledgments}}{}
\renewcommand{\headrulewidth}{.3pt}
\allowdisplaybreaks[1]
\newcommand{\dd}{\mathrm d}\newcommand{\tr}{\operatorname{Tr}}

\newcommand{\cm}{\mathrm{cm}}
\newcommand{\rr}{\mathbf r}\newcommand{\yy}{\mathbf y}\newcommand{\cc}{\mathbf c}
\newcommand{\qq}{\mathbf q}\newcommand{\ttt}{\mathbf t}
\newcommand{\D}{D_{\rm cm}^{\infty}}\newcommand{\kb}{k_{\rm B}}

\newcommand{\mat}[1]{\begin{pmatrix}#1\end{pmatrix}}
\newcommand{\Rgs}{\langle R_g^2\rangle}
\newcommand{\diff}{\mathcal V}

\newcommand{\Fa}{\mathbf F}\newcommand{\vv}{\mathbf v}\newcommand{\Ef}{\mathcal E}
\newcommand{\ree}{\langle R_e^2\rangle}

\newcommand{\ttzero}{T_{\rm t}^{(0)}}

\newcommand{\Nref}{\mathcal N}
\newcommand{\Nrm}{\mathbb M}

\newcommand{\cmax}{c_{\max}}
\newcommand{\Klag}{\mathcal K}

\newcommand{\Cr}{C_{\rm ref}}
\newcommand{\Mr}{M_{\rm ref}}

\newcommand{\etap}{\eta_{\lambda}}
\newcommand{\Rea}{\operatorname{Re}}

\newcommand{\nn}{\mathbf n}
\newcommand{\Tt}{\mathcal T}

\usepackage{array}

\newcommand{\dia}[3]{\begin{figure}[!htbp]\centering\includegraphics[width=0.8\linewidth]{#1}\caption{#2}\label{#3}\end{figure}}
\makeatletter
\renewcommand{\@biblabel}[1]{[#1]}
\renewcommand{\@seccntformat}[1]{\csname the#1\endcsname\@ifundefined{period@#1}{}{\csname period@#1\endcsname}\quad}
\newcommand{\period@section}{.}
\renewcommand{\citepunct}{,\penalty\@m\ }
\makeatother
\newcommand{\affiliation}[1]{\affiliationlines#1\relax}
\def\affiliationlines#1\& #2\relax{#1\&\\#2\par}
\begin{document}
\fancypagestyle{opening}{\fancyhead{}\renewcommand{\headrulewidth}{0pt}}
\thispagestyle{opening}
\begin{center}

{\LARGE\bfseries\color{ink}A Generalized Rouse Model for Semiflexible Gaussian Chains with Nonreciprocal Interactions \par}
\vspace{9pt}
{\large\bfseries Wen-de Tian\textsuperscript{*}}\par
\smallskip
{\small \affiliation{Center for Soft Condensed Matter Physics and Interdisciplinary Research \& School of Physical Science and Technology, Soochow University, Suzhou 215006, P. R. China}
\textsuperscript{*}Corresponding author. Email \href{mailto:tianwend@suda.edu.cn}{tianwend@suda.edu.cn}\par}
\end{center}
\begin{center}
\includegraphics[width=2.6in]{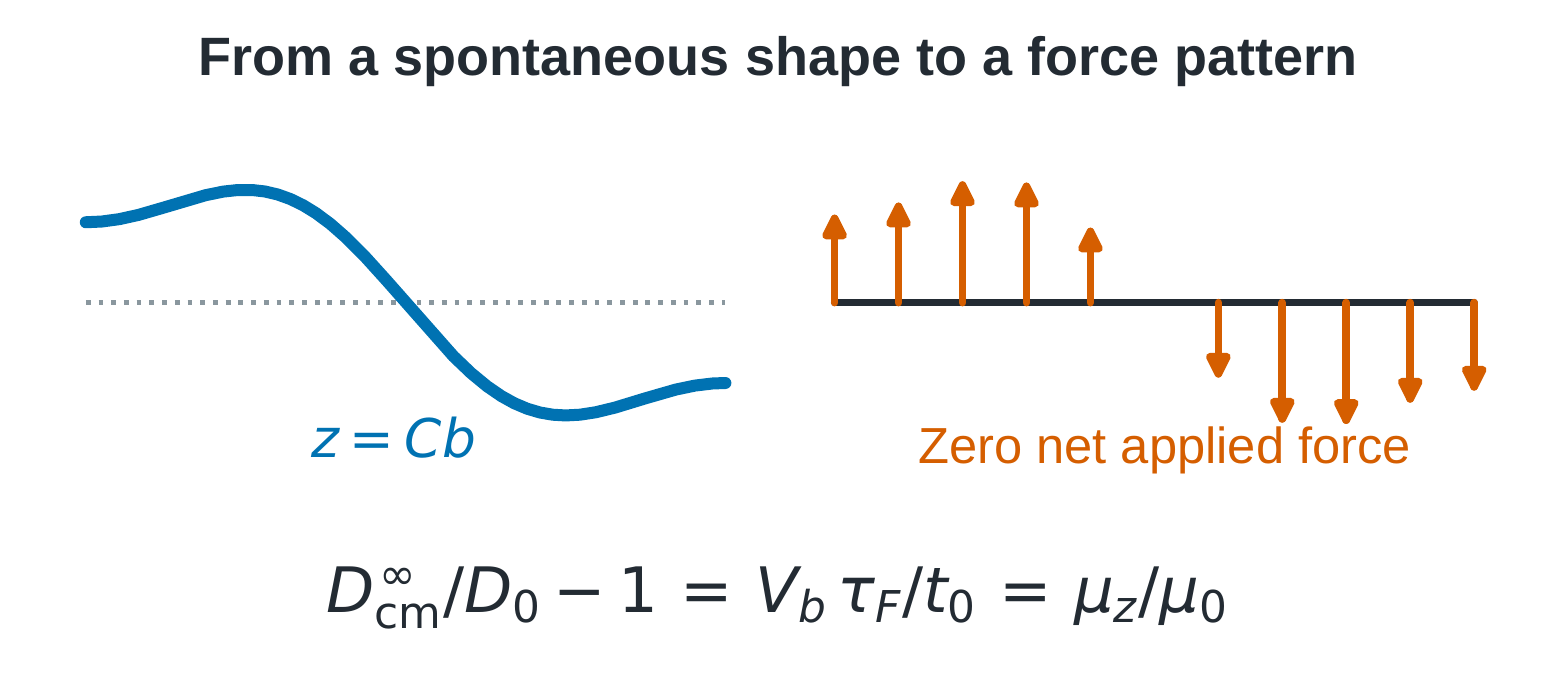}\par
{\footnotesize\sffamily For Table of Contents use only}
\end{center}
\doublespacing
\noindent{\large\bfseries\color{ink}Abstract}\par

\noindent For Gaussian polymers in thermal equilibrium, conformational fluctuations, relaxation, and mechanical response are closely related through the elastic modes of the chain. We develop a statistical theory of semiflexible Gaussian polymers to determine how nonreciprocal interactions modify these relations and affect translational diffusion. The theory distinguishes two effects of nonreciprocity: irreversible motion in conformation space and the generation of a net force by internal deformations. We show that conformational memory remains directly related to static mechanical response even when equilibrium fluctuation–response relations break down. Enhanced diffusion depends on both the magnitude and persistence of net force fluctuations and can be determined from the translational response to a suitably distributed external force. Consequently, polymers with identical conformational statistics can diffuse at different rates.

\clearpage

\section{Introduction}
The statistical physics of polymers provides a fundamental framework for understanding how chain connectivity, elasticity, and thermal fluctuations determine the conformational and dynamical properties of macromolecules\cite{Doi1986}. In thermal equilibrium, conformational fluctuations, relaxation, and mechanical response are closely related. For a Gaussian polymer with uniform local friction, softer modes exhibit larger thermal fluctuations, relax more slowly, and deform more readily under external forces\cite{Rouse1953,Winkler2003}. The translational diffusion coefficient of the polymer is determined by its total friction through the Einstein relation.

Many biological and synthetic polymers are driven out of thermal equilibrium by continuous energy consumption. Examples include cytoskeletal filaments driven by molecular motors\cite{Sanchez2011}, chromatin undergoing ATP-dependent remodeling\cite{Zhang2006,Ganji2018}, and artificial active filaments\cite{Dreyfus2005}. Theoretical studies of active polymers have commonly incorporated nonequilibrium driving through stochastic forces acting on individual monomers\cite{Eisenstecken2016,Eisenstecken2022} or propulsion forces directed along the local polymer tangent\cite{PhilippsRing2022,PhilippsLinear2022}. They have revealed a variety of phenomena, including enhanced diffusion, conformational swelling and contraction, and directed motion along the polymer backbone\cite{Winkler2020,Winkler2025,Malgaretti2026}. Energy-consuming processes can also modify the mechanical interactions between different segments of a polymer, thereby influencing how deformations and fluctuations are transmitted along the chain.

An important physical mechanism underlying such interactions is the feedback between mechanical deformation and active force generation. Molecular motors, for example, respond to mechanical loads through changes in their stepping rates, binding kinetics, and force-generating cycles\cite{Coppin1997,Visscher1999,Hayashi2008}. When this feedback depends on the polarity of the filament, a deformation of one segment can influence the force acting on another differently from the reverse process. Such a directional mechanical response cannot generally be derived from a common interaction energy, which imposes reciprocity on the mechanical couplings\cite{Scheibner2020}. Upon coarse-graining over the active machinery and the surrounding medium, the resulting effective interactions between polymer segments may become nonreciprocal\cite{Ivlev2015}. 

Recent studies of nonreciprocal interactions have linked directional mechanical coupling to collective motion and transport\cite{Brandenbourger2019,Fruchart2021}. In polymers and filaments, such interactions can modify translational diffusion\cite{Apaza2026}, promote the propagation and amplification of bending disturbances\cite{AlIzzi2026}, and alter chain conformations\cite{Anand2026}. How does nonreciprocity affect the relationship between conformational fluctuations and relaxation dynamics? Nonreciprocal coupling changes the rates at which deformations relax and can correlate the projections of the thermal forces onto different relaxation modes\cite{PhilippsLinear2022,Fyodorov2025}. As a result, the relaxation rates alone are no longer sufficient to determine the steady-state conformational properties of a polymer. At given decay rates, these correlations can enhance fluctuations\cite{Farrell1994,Ioannou1995,Siami2017}. 

The influence of nonreciprocity on polymer dynamics raises a complementary question. To what extent can the dynamical properties of a polymer be inferred from its steady-state conformational statistics? A homogeneous ring driven by tangential forces can retain its equilibrium distribution of shapes even as its internal relaxation changes\cite{PhilippsRing2022}. In an open chain, forces between segments need not cancel, so a spontaneous deformation can also set the center of mass in motion. Can the response to stretching reveal how long such a deformation persists and how much it contributes to diffusion?

Here we develop a statistical theory through generalizing the Rouse model for semiflexible Gaussian chains with uniform local friction, thermal noise, and bounded linear interactions of arbitrary range along the contour. We distinguish the coupling that drives irreversible motion between conformations from the imbalance of pair forces that drives translation. A homogeneous ring can sustain traveling deformations while retaining its equilibrium distribution of shapes. For an open chain, we show how free ends allow short-range forces to change tangent correlations far beyond their range. For certain weak interactions, the competition between mode coupling and tension adjustment reverses the change in the mean-square radius of gyration twice as the bending rigidity increases. To connect relaxation to mechanical response, we determine how a weak force must be distributed along the chain to probe the integrated correlation time of a spontaneous linear deformation. Applying this result to the deformation that generates the net force relates excess diffusion to the drift induced by opposing external forces. This connection explains why chains with identical conformational statistics and linear tensile compliance can diffuse at different rates.

\FloatBarrier
\section{Polymer Model and Equations of Motion}

\subsection{Semiflexible Gaussian Chain Model}

We consider an open semiflexible Gaussian chain of reference
contour length $L$ in three dimensions (Figure~\ref{fig1}a).
The position of a polymer segment at contour coordinate
$s\in[0,L]$ and time $t$ is denoted by $\rr(s,t)$, and the
local tangent vector is defined as $\ttt=\partial_s\rr$.
The elastic energy of the chain is given by\cite{Winkler2003}
\begin{align}
 \mathcal H
 &=\tfrac12\int_0^L
 [\sigma|\ttt|^2+\kappa|\partial_s\ttt|^2]\dd s
+\tfrac{K_{\rm e}}2
 \big[|\ttt(0)|^2+|\ttt(L)|^2\big].
 \label{H}
\end{align}
Here, $\kappa>0$ is the bending rigidity, which controls
the energetic cost of bending the chain, and $\sigma$ is a
uniform tension that controls the mean-square magnitude of
the tangent vector. The end elasticity $K_{\rm e}$ controls the cost of stretching
the two end tangents.

Following the Gaussian semiflexible chain model\cite{Winkler2003},
we impose a global constraint on the mean-square tangent,
\begin{align}
 \frac{1}{L}\int_0^L
 \langle|\ttt|^2\rangle\dd s=1.
 \label{constraint}
\end{align}
The uniform tension $\sigma$ adjusts to enforce this average constraint even in the absence of an applied end force. Local stretch and the instantaneous arc length can both fluctuate about their mean values. The coordinate $s$ labels material along the reference contour of length $L$. For two free ends, the boundary conditions are
 $\sigma\rr'-\kappa\rr'''=0$ and $n\kappa\rr''+K_{\rm e}\rr'=0$, with $n(0)=-1$, $n(L)=1$.
We fix $K_{\rm e}=\Theta/2$ for the open chain, where $\Theta=3\kb T$.
For the passive chain without additional interactions, this choice gives
$\ttzero(s,s')=\langle\ttt(s)\cdot\ttt(s')\rangle_0
=e^{-|s-s'|/\ell_p}$ even near the free ends, with
$\ell_p=2\kappa/\Theta$ and $\sigma_0=\Theta/(2\ell_p)$
(Sec.~S1). Thus $L/\ell_p$ measures chain flexibility.
Here $\ell_p$ describes the decay of correlations between the
tangent vectors. Because their magnitudes fluctuate, correlations
between their directions alone give a different measure of
persistence (Sec.~\ref{sec:orientation}).

\subsection{Nonreciprocal Interactions and Polymer Dynamics}
We now introduce additional interactions between polymer
segments that need not obey the principle of action and
reaction. To isolate the effects of nonreciprocity, we
retain the uniform local friction and thermal noise of
the Rouse model\cite{Rouse1953}. The overdamped dynamics
of the polymer are governed by
\begin{align}
 \zeta\partial_t\rr(s,t)&=\sigma\rr''-\kappa\rr''''
 +\mathbf f(s,t)+\boldsymbol\xi(s,t),\label{dim}\\
 \mathbf f(s,t)&=\int_0^L\mathcal G(s,s')
 [\rr(s',t)-\rr(s,t)]\,\dd s',\label{force}\\
 \langle\xi_\mu(s,t)\xi_\nu(s',t')\rangle
 &=2\zeta\kb T\,\delta_{\mu\nu}
 \delta(s-s')\delta(t-t').\notag
\end{align}
Here, $\zeta$ is the friction coefficient per unit
reference contour length, $\mathbf f(s,t)$ is the
additional interaction force per unit contour length,
and $\boldsymbol\xi(s,t)$ is a zero-mean Gaussian
thermal noise.

The interaction kernel $\mathcal G(s,s')$ characterizes
the strength of the force exerted by segment $s'$ on
segment $s$. Positive and negative values of
$\mathcal G(s,s')$ correspond to attractive and
repulsive interactions, respectively. The dependence
on relative displacement ensures translational
invariance, while the scalar nature of the kernel
preserves spatial isotropy. For reciprocal interactions,
$\mathcal G(s,s')=\mathcal G(s',s)$, the forces
between two segments are equal and opposite.
When $\mathcal G(s,s')\neq\mathcal G(s',s)$,
the forces no longer cancel, giving rise to a net
force on the pair (Figure~\ref{fig1}b). Such
nonreciprocal interactions allow the polymer to
exchange momentum with its surroundings. When the
forces from different pairs do not cancel over the
entire chain, internal conformational fluctuations
can drive center-of-mass motion.

The two contour labels in $\mathcal G(s,s')$ specify which segments interact. A cutoff in their contour separation imposes no condition on their instantaneous distance in space. The strength may vary from one part of the chain to another, even at fixed contour separation. We retain this full dependence on position and assume a bounded, instantaneous kernel independent of conformation and tension. We neglect hydrodynamic interactions and additional active noise, so that all departures from equilibrium arise from the nonreciprocal forces.
\dia{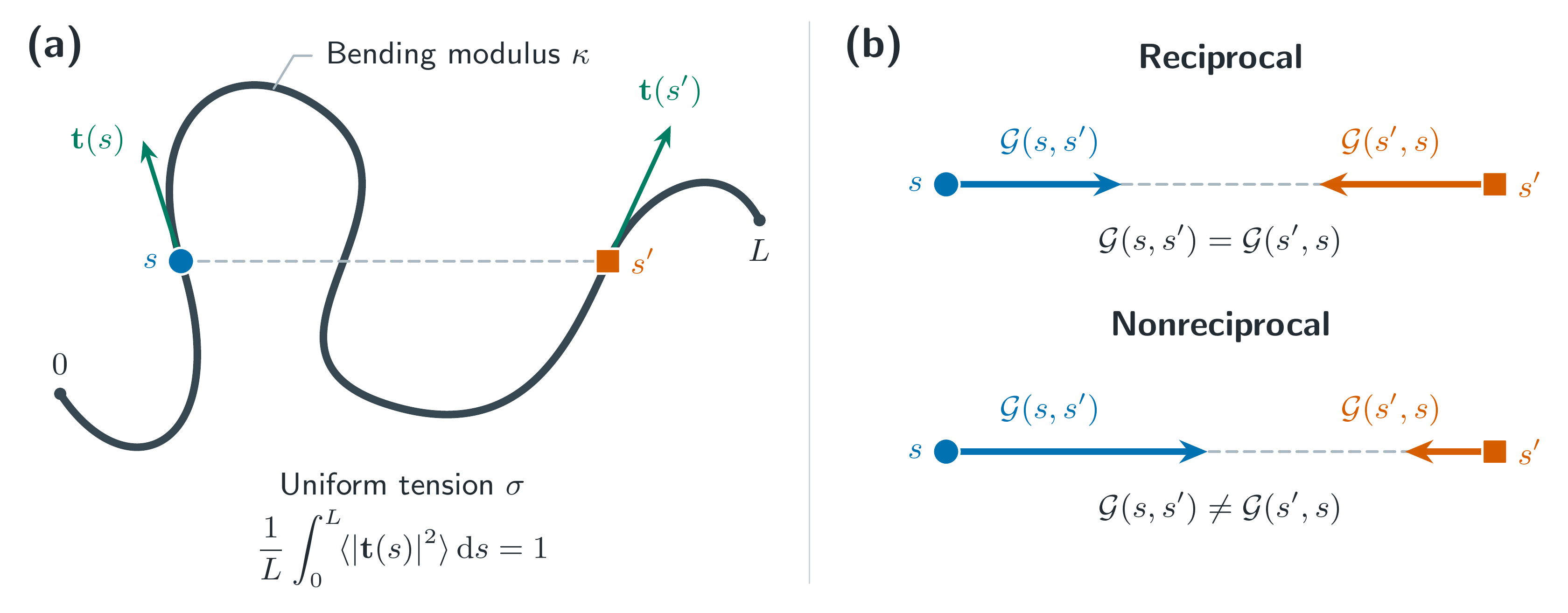}{
\textbf{Semiflexible Gaussian chain with
nonreciprocal interactions.}
(a) The local tangent vectors at $s$ and $s'$ are
shown in green. The bending rigidity $\kappa$
controls the energetic cost of bending, while the
uniform tension $\sigma$ enforces the global constraint
in Eq.~\eqref{constraint} and allows local variations
in stretch.
(b) Arrows indicate the forces acting on two equal
contour elements at the same spatial separation
for two examples with positive interaction strengths.
Unequal interaction strengths give rise to a net
force on the pair. Contributions from different
pairs can cancel.
}{fig1}
\FloatBarrier

\subsection{Internal Motion and Center-of-Mass Translation}
To understand how nonreciprocal interactions influence
polymer motion, we separate the motion of the center of
mass from the internal motion of the chain. The latter
includes both changes in polymer shape and rotations of
the entire chain about its center of mass. We introduce the dimensionless contour coordinate
$u=s/L$, position $\qq=\rr/L$, and time $\tau=t/t_0$,
where $t_0=\zeta L^3/\Theta$. The dimensionless
interaction kernel is
$A(u,v)=L^4\mathcal G(Lu,Lv)/\Theta$.
The center-of-mass position is given by
$\cc=\int_0^1\qq\,\dd u=\rr_{\cm}/L$, and the
position of each segment relative to the center of
mass is $\yy=\qq-\cc$.
We write $\yy=P\qq$, where $P$ subtracts the contour average,
and use $\langle f,g\rangle=\int_0^1 f^*g\,\dd u$.

To find which deformations move the chain, we add the forces
on all segments. The displacement of segment $u$ enters the sum
twice, through the forces it exerts and those it receives. The
difference in coupling strengths gives the weight
$b(u)=\int_0^1[A(v,u)-A(u,v)]\dd v$.
Since $\int_0^1 b(u)\dd u=0$, translating the whole chain leaves
the net force unchanged. We write $b^\dagger\yy$ for the weighted
integral $\int_0^1 b(u)\yy(u)\dd u$, with $\dagger$ denoting
the adjoint.
For a chain with free ends, the elastic forces cancel
upon integration along the contour. The center-of-mass
motion is therefore governed by the net interaction
force $\Fa=\int_0^L\mathbf f\,\dd s$ and thermal
fluctuations,
\begin{equation}
 \vv\equiv b^\dagger\yy=\frac{L}{\Theta}\Fa,\quad
 \zeta L\dot{\rr}_{\cm}=\Fa+
 \int_0^L\boldsymbol\xi\,\dd s .
 \label{vel}
\end{equation}
The dot denotes differentiation with respect to physical time.
In chain units, $\vv$ is both the net interaction force and its
contribution to the center-of-mass velocity. When $b=0$, the
center of mass diffuses thermally even if the forces within
individual pairs fail to cancel.

We next consider the relaxation of internal
conformations. In dimensionless units, the tension,
bending rigidity, and end elasticity are
$\lambda=\sigma L/\Theta$, $B=\kappa/(\Theta L)$,
and $\epsilon=K_{\rm e}/\Theta$, respectively.
The force on segment $u$ in chain units is
$(\diff\qq)(u)=\int_0^1 A(u,v)[\qq(v)-\qq(u)]\dd v$.
Stretching, bending, and end elasticity contribute
$\lambda R$, $BH$, and $\epsilon E$, respectively, to the elastic
restoring force (Sec.~S1). Together they give
$H_\lambda=\lambda R+BH+\epsilon E$. Including the pair forces
relative to the center of mass gives $M=H_\lambda-P\diff P$,
which governs the relaxation of internal deformations.
For each Cartesian component, expansion in orthonormal internal
modes gives the coupled equations
\begin{equation}\label{block}
 \dd\mat{c\\y}=
 -\underbrace{\mat{0&-b^\dagger\\0&M}}_{\Nrm}
 \mat{c\\y}\dd\tau+
 \sqrt{2/3}\,\dd\mat{\beta_0\\\beta}.
\end{equation}
Here, $\beta_0$ and $\beta$ are independent standard
Brownian motions associated with translational and
internal thermal fluctuations, respectively.
We consider stable chains for which all internal perturbations
decay exponentially at long times. The internal coordinates then
reach a stationary distribution while the center of mass remains
free to diffuse.
The coupling in Eq.~\eqref{block} acts in one direction. Translation
leaves the conformation unchanged, whereas a deformation can move
the center of mass. The weights $b(u)$ specify how the displacement of each segment
contributes to the net force. The relaxation of these displacements,
governed by $M$, determines how long the force remains correlated.

\section{Physical Origins of Internal Probability
Currents and Enhanced Diffusion}

Can the chain move irreversibly between conformations while its
center of mass diffuses at the thermal rate? Conversely, can
diffusion be enhanced while internal motion obeys detailed balance?
The answers depend on how forces from different pairs of segments
add along the contour.

\subsection{Force Imbalance and Internal Mode Coupling}
Consider two segments that pull on one another with unequal
strengths. Part of the pull brings the segments together. The
remaining force acts on both in the same direction. To separate
these effects for either attraction or repulsion, we write
$A=S+K$, where $S=(A+A^\dagger)/2$ and $K=(A-A^\dagger)/2$.
The reciprocal part $S$ produces equal and opposite forces
and changes the elastic response. The antisymmetric part $K$
produces equal forces in the same direction on each pair.
These forces can cancel across pairs while still transferring
motion between modes. Any force that survives the sum moves
the center of mass.

For each segment $u$, we compare the strength of its coupling to each neighbor with that of the reverse coupling. Summing half of these differences over all neighbors gives the local imbalance $d(u)=\int_0^1K(u,v)\dd v$. The two coupling coefficients $K(u,v)$ and $K(v,u)$ have opposite signs, so $\int_0^1d(u)\dd u=0$. The forces they generate point in the same direction because the relative displacement also changes sign. Subtracting the part
responsible for the net force leaves an internal coupling $W$
whose forces cancel for every conformation\cite{Hodge},
\begin{equation}\label{split}
 K(u,v)=d(u)-d(v)+W(u,v),\qquad
 W=PKP,\quad W1=W^\dagger1=0 .
\end{equation}
The internal restoring forces also change. Write $L_S$ for the
restoring force from reciprocal pairs and $D_d$ for the local
contribution of the imbalance, both measured relative to the
center of mass (Sec.~S2). The net force and internal relaxation
then follow from
\begin{equation}\label{origin}
 b=-2d,\qquad
 M=\underbrace{H_\lambda+L_S+D_d}_{M_{\rm s}}-W.
\end{equation}
The imbalance $d$ sets the weight $b$ of each segment displacement in the net force and also changes the restoring forces through $D_d$. Only $W$ can break detailed balance in the internal motion.

When $d=0$, the forces cancel over the chain, yet $W$ can drive a preferred sequence of conformations. This motion gives rise to an internal probability current (Sec.~IV.B) while diffusion remains thermal. Even orthogonal modes can sustain a current if they have equal stiffness and are coupled by $W$ (Sec.~S2). Conversely, with $W=0$, the internal motion obeys detailed balance even when $d\ne0$ and diffusion is enhanced.
Pair forces are reciprocal if and only if both $d$ and $W$ vanish.
Table~\ref{classes} summarizes the four possibilities and the
restriction imposed by a short interaction range.

\begin{table}[!htbp]
\centering
\small
\caption{Effects of nonreciprocal interactions on
internal dynamics and center-of-mass diffusion
at fixed $S$. The third column gives the contribution
of $K$ to $M$ before the tension adjusts.
The current matrix $J$ and the long-time
diffusion coefficient $\D$ follow from
Eqs.~\eqref{jw} and \eqref{unify}, respectively,
with $D_0=\kb T/(\zeta L)$. The last column
indicates whether each case is possible for an
open chain with a strict interaction cutoff
$0<h\le1/2$.}
\label{classes}
\setlength{\tabcolsep}{5pt}
\begin{tabular}{@{}cclccc@{}}
\toprule
$d$ & $W$ & Internal contribution
& Current & Diffusion & $0<h\le1/2$\\
\midrule
0 & 0 & None
& $J=0$ & $\D=D_0$ & Yes\\
$\ne0$ & 0 & $D_d$
& $J=0$ & $\D>D_0$ & No\\
0 & $\ne0$ & $-W$
& $J\ne0$ & $\D=D_0$ & Yes\\
$\ne0$ & $\ne0$ & $D_d-W$
& $J\ne0$ & $\D>D_0$ & Yes\\
\bottomrule
\end{tabular}
\end{table}

\subsection{Chain Connectivity and Net-Force Generation}
Because adjacent segments are connected, a force imbalance
localized near the ends can couple translation to the shape of
the entire chain. To identify the bends that contribute, we express the
net force in terms of the local tangents.
Consider a cut at position $a$. In the integral of $d$ from $0$ to $a$, each pair entirely within this interval contributes both $K(u,v)$ and $K(v,u)$. These two coupling coefficients cancel. The corresponding forces on the two segments point in the same direction because the relative displacement also changes sign upon exchanging the labels. Only couplings across the cut contribute to the integral of $d$,
\begin{equation}
 Q(a)=\int_0^a d(u)\dd u
 =\int_0^a\dd u\int_a^1 K(u,v)\dd v ,
 \quad
 \vv=2\int_0^1 Q(a)\,\partial_a\qq(a)\,\dd a .
 \label{cut}
\end{equation}
The second relation follows by integration by parts, since
$Q(0)=Q(1)=0$. The total coupling across a contour position $a$
sets the weight of the tangent there. For example, if $d$ is
confined to the two end regions, $Q$ is constant between them.
When this constant is nonzero, the entire intervening portion
contributes in proportion to the vector joining its ends.

Bending also plays an important role in force
generation. When $\int_0^1Q(a)\dd a=0$, the
net force vanishes for a uniformly stretched
straight chain. In a bent conformation, however,
tangent vectors at different contour positions
point in different directions, and their weighted
contributions need not cancel. Bending fluctuations
can therefore generate a net force even when the
corresponding straight chain experiences none.

\subsection{Role of the Interaction Range}

A restriction on which segments can interact links the two
effects in Table~\ref{classes}. Suppose that $K(u,v)=0$ for
$|u-v|>h$ on an open chain. If the range is at most half the
contour length, $0<h\le1/2$, the internal coupling $W$ can vanish
only when $K=0$. Any nonreciprocal interaction within this range
therefore breaks detailed balance in the internal motion. In particular, enhanced
center-of-mass diffusion must be accompanied
by internal probability currents. Internal
probability currents, however, can still exist
without enhanced diffusion.

The origin of this restriction can be understood
from Eq.~\eqref{split}. When $W=0$, segments
separated by more than $h$ must satisfy
$d(u)=d(v)$. For $h\le1/2$, these equalities
connect almost all positions along the contour
through the two end regions, requiring $d$ to
be constant. Since $\int_0^1d(u)\dd u=0$,
this constant must vanish. 
For $h>1/2$, the central portion of the chain
can interact with the entire contour. A nonzero
$d$ with zero mean can then be confined to the
region $[1-h,h]$ while maintaining $W=0$
(Sec.~S2). Consequently, sufficiently long-ranged
nonreciprocal interactions can enhance
center-of-mass diffusion without breaking
detailed balance in the internal dynamics.
The value $h=1/2$ follows from the geometry of a continuous open chain with a strict cutoff. An interaction that decays with contour separation but retains a tail across the chain need not obey this restriction.

\FloatBarrier
\section{Stationary Conformations and Probability Currents}

A steady distribution of shapes tells us how often the polymer
visits each conformation. Can nonreciprocal forces change the order
of these visits while preserving the entire equilibrium distribution?

\subsection{Steady-State Conformations and Chain Tension}

For the linear polymer model considered here, the
steady-state conformational distribution is Gaussian
and is completely determined by
$C_{ij}=\langle\yy_i\cdot\yy_j\rangle$, with
covariance $C/3$ for each Cartesian component.
The steady-state conformations and chain tension
are determined jointly by the equations
\begin{equation}\label{stat}
 MC+CM^\dagger=2I,\qquad \tr(RC)=1 .
\end{equation}
The first equation describes the balance between
thermal fluctuations and conformational relaxation,
while the second determines $\lambda$ through
the global length constraint. 
Without additional interactions, $M_0=H_{\lambda_0}$ and
$C_0=M_0^{-1}$. When interactions change the mean-square tangent
at fixed tension, $\lambda$ must adjust to restore the constraint.
The constraint fixes $\tr(RC)$, leaving the mean-square radius of
gyration $\Rgs=L^2\tr C$ free to change. Sections~S3 and S4 discuss
the tension and stability of the steady states.

\subsection{Probability Currents and Broken Detailed Balance}

At equilibrium, a sequence of conformational changes and its
time reverse are equally probable. A preference for one direction
gives a stationary probability current. For the Gaussian chain,
the antisymmetric matrix $J$ describes this current\cite{Godreche2019,Lunardi2020},
\begin{equation}\label{J}
 J=MC-I=\tfrac12(MC-CM^\dagger),\qquad
 J^\dagger=-J,\qquad M=(I+J)C^{-1}.
\end{equation}
Detailed balance corresponds to $J=0$.
Equation~\eqref{J} shows that the internal
relaxation dynamics are completely determined
by $C$ and $J$. Thus, polymers with identical
conformational distributions can exhibit
different relaxation dynamics.

The strength of the current $J$ depends on both the mechanical coupling $W$ and the amplitudes of the fluctuations it mixes. Equations~\eqref{origin} and \eqref{J} give
\begin{equation}\label{jw}
 CJ+JC=-2CWC,\qquad
 J_{ij}=-\frac{2c_i c_j}{c_i+c_j}W_{ij}
 \quad(C\psi_i=c_i\psi_i).
\end{equation}
Each $\psi_i$ describes the displacement of the segments in a
principal mode of conformational fluctuations. With $\int_0^1|\psi_i(u)|^2\dd u=1$, the mode amplitudes are
uncorrelated
at equal times, with variances $c_i$ summed over the three
Cartesian components. The most strongly fluctuating mode has variance $\cmax$.
These modes need not relax independently. Equation~\eqref{jw}
shows that a current flows precisely when $W\ne0$. In particular,
two modes of equal variance can exchange amplitude without changing
their individual variances. When their variances
differ, the restoring forces inferred from equilibrium fluctuations
can differ from the actual restoring forces. Section~S3 gives the
correction in terms of the two variances and their coupling.

\subsection{Preservation of Equilibrium Conformations}\label{sec:preserve}

Consider a reciprocal reference chain with the same temperature,
bending rigidity, and boundary conditions. We denote its covariance
by $\Cr=\Mr^{-1}$ and its tension by $\lambda_{\rm ref}$.
For two modes of equal stiffness, a rotation of their amplitudes leaves the elastic energy unchanged and can preserve the equilibrium distribution. Can other couplings preserve the same distribution? For a continuous chain we keep the reciprocal part $S$ fixed and add a bounded antisymmetric interaction $K$. We find (Sec.~S5)
\begin{equation}\label{skewpres}
 C=\Cr\ \Longleftrightarrow\
 \lambda=\lambda_{\rm ref},\quad
 d=0,\quad [W,\Cr]=0.
\end{equation}
The tension must remain unchanged, the net force must vanish in
every conformation, and $W$ can couple only modes of equal
equilibrium variance. Under these conditions internal motion
can be irreversible while the center of mass diffuses thermally.

Matching the radius of gyration alone is a much weaker test.
For a Gaussian chain, the mean-square distances between all
labeled pairs of segments determine the entire covariance $C$.
Averaging these distances at fixed contour separation can hide
local changes, particularly near the ends.

The restriction on $S$ matters when comparing two driven chains
as well. At fixed $S$ and material parameters, chains with identical
conformational statistics have the same tension and the same
net-force profile $b$. Only couplings
between modes of equal variance can differ (Sec.~S16). If all
mode variances are distinct, changing the dynamics while preserving
the distribution of shapes therefore requires a change in reciprocal
forces as well.

\subsection{Conformational Response of Rings
and Open Chains}
\dia{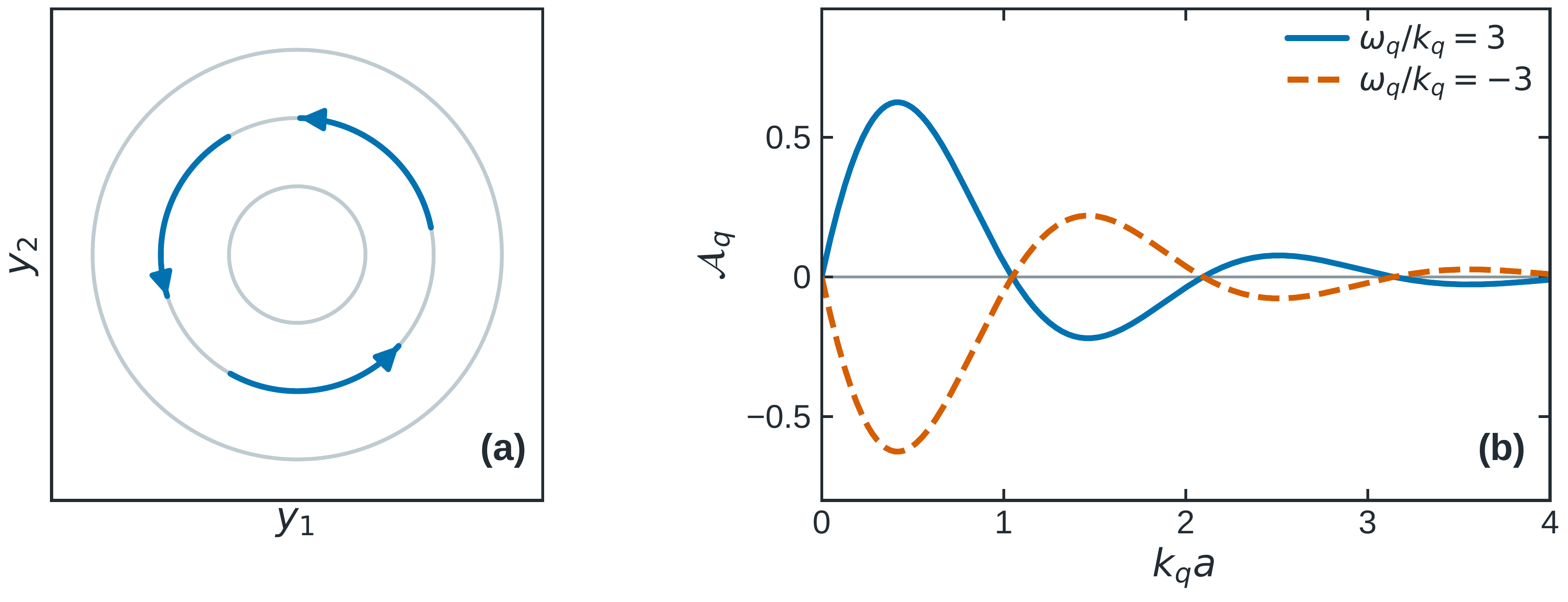}{
\textbf{Irreversible internal motion with
unchanged equilibrium conformations in a
homogeneous ring.}
(a) Stationary distribution of a cosine--sine
mode pair for one Cartesian component. Arrows
indicate the direction of the probability
current in conformational space.
(b) Reversing the polarity of the interaction
reverses the sign of $\mathcal A_q$ while
preserving the stationary distribution in (a).
}{fig2}
On a homogeneous ring, shifting a deformation along the contour
costs no elastic energy. The sine and cosine waves of a given
wavelength therefore provide a natural pair of equally fluctuating
modes.
For the ring considered here, we set $S=0$, impose periodic boundary conditions,
remove the end energy, and require
$\int_0^L\ttt\,\dd s=0$.
At each wavenumber $q=2\pi n$, $n\ge1$, a homogeneous
antisymmetric interaction rotates the two mode amplitudes.
In the cosine--sine basis, the dynamics and
stationary fluctuations of each mode pair
are characterized by
\[
 M_q=\mat{k_q&\omega_q\\-\omega_q&k_q},
 \qquad C_q=k_q^{-1}I,\qquad
 k_q=\lambda_{0,\rm r}q^2+Bq^4 .
\]
Here, $\lambda_{0,\rm r}$ is the passive ring
tension, and $\omega_q$ is the angular frequency of the traveling wave.
Its phase advances by
$\omega_q a$ in a reduced time $a=t/t_0$.
The rotation changes the temporal evolution of
the two modes while preserving their fluctuation
amplitudes and joint probability distribution
(Figure~\ref{fig2}a).

This irreversible motion can be detected through
time-dependent cross correlations between the
two modes. With $\Klag(a)=e^{-Ma}C$, where
the first index refers to the later time, the normalized difference between
the two cross correlations is
$\mathcal A_q(a)\equiv
[\Klag_{21}(a)-\Klag_{12}(a)]/(2/k_q)
=e^{-k_qa}\sin(\omega_q a)$.
Reversing the polarity of the interaction
reverses the direction of circulation and
the sign of $\mathcal A_q(a)$ while leaving
the conformational distribution unchanged
(Figure~\ref{fig2}b). 
The coexistence of equilibrium conformational
statistics and nonequilibrium dynamics has also
been observed in homogeneous ring polymers
under tangential driving\cite{PhilippsRing2022}.
Here the equal variances of the two modes explain why the same
mechanism works for any bounded homogeneous antisymmetric
interaction. A spatially varying interaction can also couple
modes of unequal variance and thereby change the distribution.

Free ends break the symmetry under shifts along the contour.
For the passive open chain without additional reciprocal
interactions, all internal mode variances within a Cartesian
component are distinct (Sec.~S5). By Eq.~\eqref{skewpres},
adding any nonzero bounded antisymmetric interaction alone
then changes the conformational distribution. The example in Sec.~\ref{sec:localized} preserves that distribution by varying the reciprocal forces as well. Even when individual mode variances change, their gains and losses can cancel in the radius of gyration.

\FloatBarrier
\section{Polymer Size and Intrachain Correlations}

How do nonreciprocal interactions change polymer size, and what
can the size tell us about correlations between segments? The global constraint fixes the total tangent variance,
but the chain can still swell if more of that variance shifts to
long wavelengths. Even at fixed mean-square radius of gyration and mean-square end-to-end
distance, the degree of alignment between segments can vary.

\subsection{Mode Coupling and Polymer Contraction}

To isolate the effect of nonreciprocal mode coupling, we first
hold the symmetric part of the restoring force, $M_{\rm s}$, fixed
and vary the strength $p$ of the antisymmetric coupling in
$M=M_{\rm s}-pW$. When $M_{\rm s}>0$, increasing $|p|$ contracts
the chain if $W$ couples modes of $M_{\rm s}$ with different
stiffnesses.
Coupling only modes of equal stiffness leaves the size unchanged.

The thermal noise is unchanged, but its projections onto nonorthogonal modes are correlated. These correlations can enhance fluctuations at given
decay rates~\cite{Ioannou1995,Siami2017,Fyodorov2025}. The coupling
can also change the decay rates themselves. To separate these effects,
we compare the driven chain with two reference systems. One has
orthogonal modes with the observed decay rates $\Rea\mu_i$, where
$\mu_i$ are the eigenvalues of $M$. The other has the same restoring
force $M_{\rm s}$ with the coupling switched off. Their displacement
variances bound the size of the driven chain (Sec.~S6),
\[
 \sum_i\frac{1}{\Rea\mu_i}
 \ \le\ \frac{\Rgs}{L^2}=\tr C\
 \le\ \tr M_{\rm s}^{-1}.
\]
The lower bound still holds if the symmetric force alone would
destabilize some modes, provided the full dynamics remain stable.
In Figure~\ref{fig3}a the two rates approach one another. The softer mode loses more displacement variance than the stiffer mode gains. The shift in decay rates thus more than offsets the enhancement from correlations at fixed rates. If the coupling changes the mean-square tangent, the tension must adjust to restore the constraint. This changes the restoring forces themselves.

\subsection{Chain Tension and Rigidity-Induced Reversals in Polymer Size}

A decrease in tension allows larger conformational fluctuations.
Can this gain outweigh the loss caused by mode coupling? We compare
the driven chain with a passive chain ($S=K=0$) at
the same $\kappa$, $L$, $T$, and $K_{\rm e}$. Each chain satisfies
the same constraint on the integrated tangent variance at its own
tension. Let $\Nref=\tr C_0$, $\delta C=C-C_0$, and
$\delta\lambda=\lambda-\lambda_0$, where the subscript $0$ denotes
the passive chain. The relative
change in the mean-square radius of gyration has four contributions
(Sec.~S7),
\begin{equation}\label{four}
 \Delta=\frac{\Rgs}{\Rgs_0}-1
 =\Delta_S+\Delta_d+\Delta_{\rm cov}+\Delta_{\rm tens},
\end{equation}
with
\[
\begin{aligned}
 \Nref\Delta_S&=-\tr(L_SC^2),\\
 \Nref\Delta_d&=-\tr(D_dC^2),\\
\Nref\Delta_{\rm cov}&=-\sum_{i,j} k_i|\delta C_{ij}|^2,\\
 \Nref\Delta_{\rm tens}&=-\delta\lambda\,\tr(RC^2).
\end{aligned}
\]
An attractive reciprocal interaction ($S\ge 0$ everywhere)
favors contraction, $\Delta_S\le 0$. The nonreciprocal interaction
can bias different parts of the chain toward swelling or contraction.
The contribution of the local imbalance is
$\Nref\Delta_d=-\int_0^1 d(u)\Psi(u)\dd u$. Its weight
$\Psi(u)=\int_0^1 C(u,v)^2\dd v$ measures how strongly the
displacement of segment $u$ correlates with motion elsewhere
along the chain.
A region with $d(u)<0$ favors swelling, especially when its
displacement is strongly correlated with the rest of the chain.
This contribution is confined to the ends only if $d(u)$ is.

In $\Delta_{\rm cov}$, $k_i$ is the stiffness of passive elastic mode $i$, and
$\delta C_{ij}$ is the change in the correlation of mode amplitudes
$i$ and $j$ in that same basis. This contribution to the size
change is always nonpositive. A drop in tension makes
$\Delta_{\rm tens}$ positive. All four terms refer to the same
driven chain, so changing one interaction can affect several terms.
To isolate the effect of nonreciprocity at fixed $S$, we include
$S$ in the reciprocal reference, recompute its tension, and omit
$\Delta_S$ (Sec.~S7).

\paragraph{Swelling in the absence of a net force.}
For $S=d=0$ the forces sum to zero in every conformation. In Eq.~\eqref{four} only the covariance and tension terms remain. Both use the mode correlations at the adjusted tension. The coil swells precisely when $(\lambda_0-\lambda)\tr(RC^2)>
\sum_{i,j} k_i|\delta C_{ij}|^2$.

To see how swelling comes about, we first hold the tension at its passive value. The size change then reduces to $\Delta_{\rm cov}\le 0$ evaluated at that fixed tension. Allowing the tension to adjust also changes the mode correlations. The size difference between the two calculations thus includes the effect of these changes as well as $\Delta_{\rm tens}$.

\paragraph{Two coupled elastic modes.}
The competition is particularly simple when the drive acts on
only two modes. For $M=H_\lambda-pW$, we consider the steady state
whose tension varies smoothly from its equilibrium value as $p$
increases from zero.
We select two passive elastic modes, $M_0\phi_i=k_i\phi_i$
and $M_0\phi_j=k_j\phi_j$. One is symmetric and the other
antisymmetric under exchange of the chain ends. We take $k_i<k_j$ and couple them through
$W=\omega(\phi_i\otimes\phi_j-\phi_j\otimes\phi_i)$.
Reversing the drive is equivalent to exchanging the chain ends.
The size and tension are therefore unchanged under $p\to-p$.

At the passive tension, the softer mode loses more displacement
variance than the stiffer mode gains. Denote the net loss by
$L_{ij}>0$. The length constraint weights each mode by the slope of its displacement profile.
A unit of displacement variance in mode $i$ contributes
$r_i=\int_0^1|\phi_i'|^2\dd u$ to the mean-square tangent.
The change in integrated tangent variance is $-\rho_{ij}L_{ij}$,
where, for $\nu_i=1/k_i$,
$\rho_{ij}=(r_i\nu_i-r_j\nu_j)/(\nu_i-\nu_j)$.

If the coupled pair loses tangent variance, the tension falls.
All modes can then fluctuate more strongly, including those outside
the pair. Near equilibrium, restoring one unit of tangent variance
recovers $\etap=\tr(RC_0^2)/\tr(RC_0RC_0)$ units of displacement variance.
Thus $\rho_{ij}$ depends on the coupled pair, while $\etap$ measures
the response of the whole chain. At weak drive, $\etap\rho_{ij}$ gives the size change due to tension adjustment in units of the loss at fixed tension
(Sec.~S7),
\begin{equation}\label{pairsign}
 \Nref\Delta=
 \underbrace{-L_{ij}}_{\text{fixed tension}}
 +\underbrace{\etap\rho_{ij}L_{ij}}_{\text{tension adjustment}}
 +O(p^4).
\end{equation}
The chain swells if $\etap\rho_{ij}>1$ and contracts
if $\etap\rho_{ij}<1$. At equality, the two effects cancel to order $p^2$.
For any finite $\kappa>0$, the choice of the coupled pair can produce
either response (Sec.~S7).

\paragraph{From contraction to swelling and back.}
How does the same interaction affect a flexible chain and a stiff one? The shapes of the elastic modes change with bending rigidity. Coupling the same pair of elastic modes would therefore change the interaction along the contour. We instead fix two contour harmonics. Each overlaps several elastic modes on an open chain. Cross correlations between these modes contribute to the tangent variance and hence to the tension adjustment (Sec.~S7). With
$e_m(u)=\sqrt{2}\cos(m\pi u)$, we take
$M=H_\lambda-pW_{mn}^{\rm h}$ for $m$ and $n$ of opposite parity and
define
\[
 W_{mn}^{\rm h}=e_m\otimes e_n-e_n\otimes e_m,\qquad
 \Xi_{mn}(B)=\lim_{p\to0}\frac{\Delta(B,p)}{p^2}.
\]

To quantify how redistribution among wavelengths changes the size,
let $p_n=(n\pi)^2\langle e_n,C e_n\rangle$ be the fraction of
tangent variance in harmonic $n$, and let $p_{n,0}$ be its passive
value. Each harmonic contributes to the mean-square radius of
gyration in proportion to the square of its wavelength at fixed
tangent variance,
\begin{equation}\label{weights}
 \sum_{n\ge1}p_n=1,\qquad
 \frac{\Rgs}{L^2}=\sum_{n\ge1}\frac{p_n}{(n\pi)^2}.
\end{equation}
The same amount of tangent variance contributes 100 times as much
to $\Rgs$ in the first harmonic as in the tenth. A shift of tangent
variance toward longer wavelengths therefore favors swelling.
Gains and losses at different wavelengths can also cancel in
$\Rgs$ (Sec.~S7).

For the fixed $(2,3)$ coupling, the weak-drive response changes
from contraction to swelling near $B=0.069$ and back to a much
weaker contraction near $B=0.637$ (Figure~\ref{fig3}b). Each
comparison is with the passive chain at the same bending rigidity.
The first reversal occurs as the drop in tension restores a larger share of the tangent variance at long wavelengths. The fraction restored in the first contour harmonic rises from $16\%$ at $B=0.02$ to $69\%$ at $B=0.15$. For the same loss of tangent variance, the coil now shrinks less at fixed tension and expands more as the tension falls. At $B=0.15$, the resulting gain in displacement variance exceeds the loss at fixed tension (Sec.~S7).

The second reversal reflects a change in which fluctuations the
drive suppresses. Although the imposed interaction remains fixed,
the shapes of the elastic modes change with bending rigidity. At
higher stiffness the third contour harmonic overlaps more strongly
with the slowest elastic mode. Coupling this slow mode to faster
ones suppresses fluctuations that contribute strongly to $\Rgs$. The loss of displacement variance eventually exceeds
the recovery, and the chain contracts again. At $B=1$, about
$83\%$ of the restored tangent variance still goes into the
longest harmonic, but the drop in tension compensates for only
$99\%$ of the loss in displacement variance. Removing the couplings
to the slowest mode restores swelling at high stiffness. This test
also changes how the other mode contributions combine, so it does
not isolate the contribution of a single mode (Figure~S1 and Sec.~S7).

Because the loss and recovery nearly cancel at high stiffness, a small change in the spatial pattern of the interaction can shift the second crossing appreciably (Sec.~S7). For $(2,5)$ both crossings move to lower stiffness. For $(1,2)$ the chain contracts at every stiffness sampled. These reversals concern the weak-drive change in $\Rgs$. At finite drive, both the size change and the locations of the crossings require a separate calculation. All three couplings have $b=0$, so diffusion remains thermal throughout.

\dia{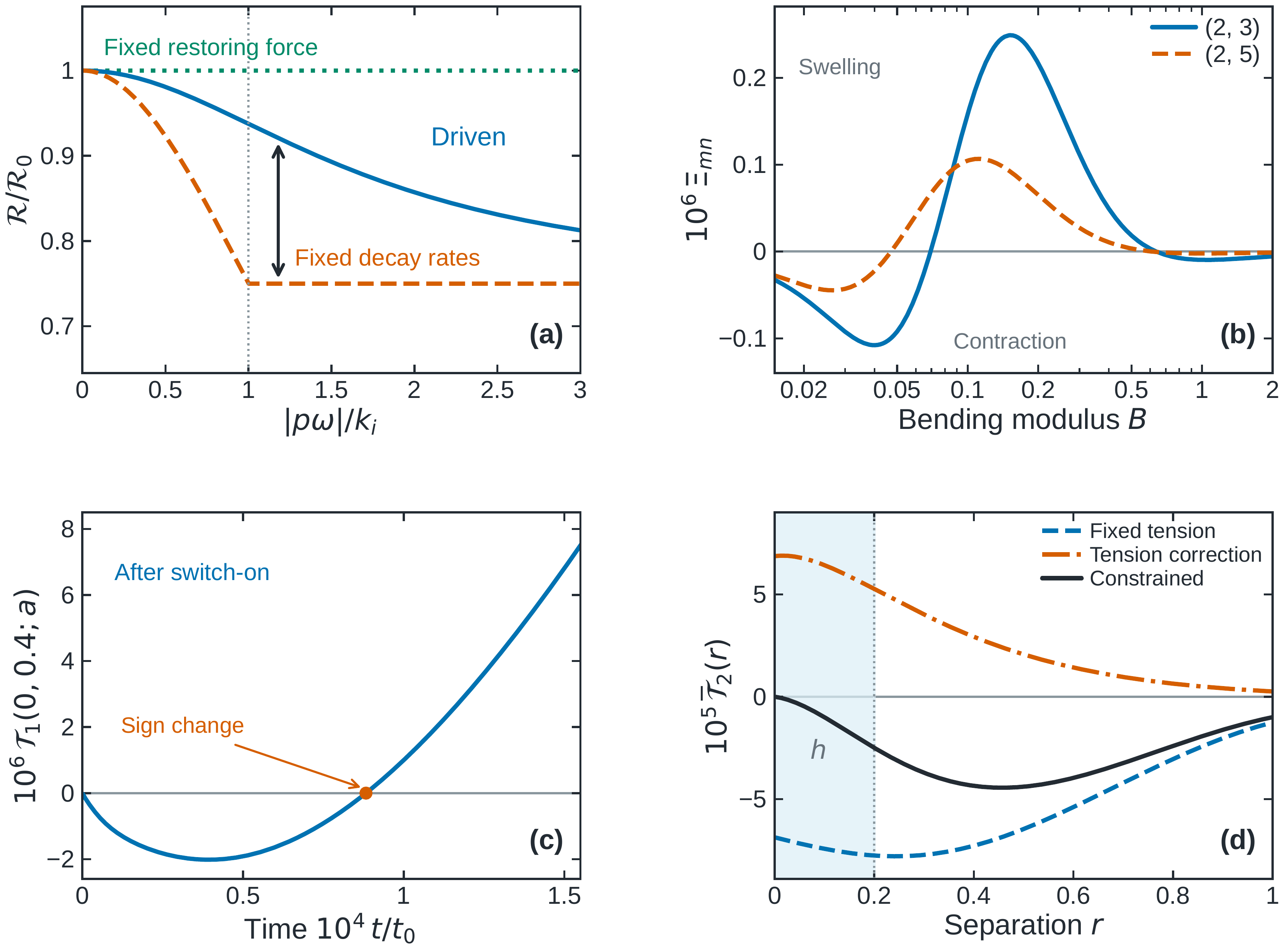}{\textbf{Redistribution of conformational fluctuations.}
(a) Total displacement variance $\mathcal R=C_{ii}+C_{jj}$ of a
coupled pair, normalized by its uncoupled value
$\mathcal R_0=k_i^{-1}+k_j^{-1}$ at fixed symmetric restoring force,
with $k_j=3k_i$. The decay rates merge at $|p\omega|/k_i=1$.
The arrow marks the excess variance relative to orthogonal modes
with the same decay rates.
(b) Weak-drive size coefficient $\Xi_{mn}(B)$ for the fixed harmonic
couplings $(2,3)$ and $(2,5)$. Positive values indicate swelling
and negative values indicate contraction.
(c,d) A separate example with an antisymmetric interaction of
constant magnitude within the range $h=0.2$ at $B=0.1$.
(c) First-order transient change in the tangent correlation between
$u=0$ and $v=0.4$.
(d) At fixed separation $r$, reflection symmetry cancels the
first-order change upon averaging over starting positions. The solid
curve shows the second-order stationary change including tension
adjustment. Shading indicates $r\le h$.}{fig3}

\FloatBarrier
\subsection{Tangent Correlations Beyond the Interaction Range}

The harmonics in Figure~\ref{fig3}b extend over the whole contour. If each segment interacts only with neighbors within a fixed distance along the contour, how far along the chain do the changes in tangent correlations extend? To relate these changes to the radius of gyration and the end-to-end distance, we use the tangent covariance
$\Tt(u,v)=\langle\partial_u\qq(u)\cdot\partial_v\qq(v)\rangle$.
For the passive chain without additional interactions, $\Tt_0(u,v)=\ttzero(Lu,Lv)$.
For an open chain, integrating the tangent along a subchain
gives the displacement between its ends. The mean-square
radius of gyration is half the mean-square separation averaged
over all pairs of points. Both size measures thus follow from the
same tangent correlations,
\begin{equation}\label{coil}
\begin{aligned}
 \frac{\Rgs}{L^2}
 &=\iint [\min(u,v)-uv]\,\Tt(u,v)\,\dd u\,\dd v,\\
 \frac{\ree}{L^2}
 &=\iint \Tt(u,v)\,\dd u\,\dd v .
\end{aligned}
\end{equation}
Every tangent pair carries the same weight in the mean-square
end-to-end distance. In $\Rgs$, a pair with $u<v$
has weight $u(1-v)$, proportional to the number of subchains spanning
both points. At a given separation, pairs near the middle of the chain
therefore carry more weight than pairs near either end. In the net-force variance the pair weight is proportional to $Q(u)Q(v)$ [Eq.~\eqref{cut}]. A change in the same tangent correlations can thus affect force fluctuations and coil size quite differently (Sec.~VII.A).

\paragraph{How a finite-range force changes distant correlations.}
Chain connectivity and bending rigidity already correlate
segments beyond the range of their direct interaction. A local
force can change these correlations as soon as it is applied.
As the chain relaxes, the disturbance spreads along the contour,
and a change in the uniform tension affects the whole chain.
Section~S8 separates these contributions.

Consider a purely antisymmetric kernel with $S=0$ and
$K(u,v)=p\,k(v-u)$, where $k$ is odd and vanishes outside $[-h,h]$,
with $0<h<1/2$. Farther than $h$ from either end,
each segment has neighbors on both sides. For two such segments,
the contributions to the initial change in their tangent correlation
cancel to first order in $p$. Neighbors at opposite contour offsets
enter with opposite coupling strengths and equal combined passive
correlations. This cancellation applies to the initial rate. Subsequent elastic relaxation can change correlations in the interior. At a free end the missing neighbors on one side permit an immediate response.
For the left end and a point $h<v<1-h$, the initial rate of change
of the tangent correlation per unit drive is (Sec.~S8)
\[
 \mathcal S_{\rm t}(0,v)
 =e^{-v/X}\int_0^h k(x)(e^{-x/X}-1)\,\dd x ,
 \qquad X=\ell_p/L .
\]
For $k(x)\ge 0$ on $(0,h)$ with positive integral, this rate is
negative even though the two points lie beyond the interaction
range. Its decay with separation is set by the passive persistence
length. A response beyond the cutoff thus need not signal a new
correlation length.

\paragraph{A reversal during relaxation.}
Let the interaction have equal magnitude and opposite signs ahead
of and behind each segment, with $k(x)=\operatorname{sgn}(x)/h^2$
for $|x|\le h$. At $h=0.2$ and $B=0.1$, after a weak positive drive
is switched on, the tangent correlation between $u=0$ and $v=0.4$
first falls below its passive value and then rises above it
(Figure~\ref{fig3}c). At first order, each pair of passive modes
contributes its stationary amplitude multiplied by
$1-e^{-(k_i+k_j)a}$. The initial slope weights each amplitude by
$k_i+k_j$, giving fast modes greater influence at early times.
The slowest pair of opposite symmetry, $(1,2)$, contributes positively and accounts for nearly the entire stationary change (Sec.~S8). The deviation from the passive value can thus reverse sign even though each term relaxes without oscillation.

\paragraph{Contribution to polymer contraction.}
A pair near the right end has a first-order response opposite to
that of its mirror image near the left end. Averaging over all
starting positions at fixed separation $r=|v-u|$ cancels these
responses (Figure~\ref{fig3}d). Mirror pairs also have equal weights
in each size measure in Eq.~\eqref{coil}. The leading change in
both sizes is therefore quadratic in the drive.
In the stationary state of this example, pairs beyond the cutoff
($r>h$) account for
$56\%$ of the net decrease in $\Rgs$ and $86\%$ of the net decrease
in $\ree$ at second order (Sec.~S8). These fractions refer to the separation $r$ of the two tangents being observed. All direct interactions lie within $r\le h$. The drop in tension compensates for more of the contraction from nearby pairs than from distant pairs. Figure~\ref{fig3}d averages pairs at fixed separation with equal weights. To obtain the fractions for $\Rgs$, we apply the position-dependent weight in Eq.~\eqref{coil} to each pair before averaging.

\subsection{Orientational Persistence at Fixed Bending Rigidity}\label{sec:orientation}

In a Gaussian chain, local stretch can increase the tangent correlation even if the two segments retain the same relative orientation. To isolate alignment we use the unit tangent
$\nn(u)=\ttt(u)/|\ttt(u)|$ and its correlation
$U_n(u,v)=\langle\nn(u)\cdot\nn(v)\rangle$.
The local mean-square tangent magnitude $m(u)=\Tt(u,u)$
includes fluctuations in local stretch. The constraint fixes its average,
$\int_0^1m(u)\,\dd u=1$, while allowing it to vary along the chain.

At small contour separation $x=L|v-u|$, bending rigidity fixes
the mean-square change in the tangent vector,
$\langle|\ttt(u)-\ttt(v)|^2\rangle=(3\kb T/\kappa)x+O((x/L)^2)$.
A given transverse change in the tangent vector produces a larger
rotation when the tangent is shorter. Averaging over the Gaussian
distribution of tangent vectors in three dimensions gives the local
orientational persistence length (Secs.~S9 and S10)
\begin{equation}\label{loc}
\begin{aligned}
 \ell_n(u)&\equiv\lim_{v\to u}\frac{x}{1-U_n(u,v)}
 =\frac{\ell_p}{2}m(u),\\
 \int_0^1\ell_n(u)\,\dd u&=\frac{\ell_p}{2}.
\end{aligned}
\end{equation}
The factor of two arises from fluctuations in the Gaussian tangent
magnitude. At fixed $\kappa$ and temperature, the drive can redistribute
orientational persistence along the chain while leaving its contour
mean unchanged.

Averaging the orientational correlation along the chain before
extracting a persistence length can give a smaller value. Let $\overline U_n(r)$
denote the average of $U_n(u,u+r)$ over starting positions
$0\le u\le 1-r$ at fixed $r=x/L$. Regions of smaller $m(u)$ contribute a steeper initial decay. Averaging the slopes at $x=0$ therefore gives the harmonic mean of the local persistence lengths,
$\ell_{n,\rm av}^{-1}=\int_0^1\ell_n(u)^{-1}\,\dd u$.
The length constraint then gives
$(\ell_p/2)/\ell_{n,\rm av}-1=\int_0^1[m(u)-1]^2/m(u)\,\dd u\ge0$.
A uniform chain with $m(u)=1$ gives $\ell_{n,\rm av}=\ell_p/2$.
Any spatial variation in $m(u)$ lowers this measured persistence
length, even though the bending rigidity remains unchanged.

The initial slope probes only short separations. The integrated
orientational correlation
$\mathcal P_n=L\int_0^1(1-r)\overline U_n(r)\,\dd r$
can nevertheless increase. Near equilibrium this integral and the mean-square tangent at a chosen interior point can vary independently at fixed $\Rgs$ and $\ree$. In Figure~S2 both sizes are unchanged to first order. Keeping them fixed at higher orders requires further adjustments of the interactions (Sec.~S11).

\FloatBarrier
\section{Conformational Memory and Mechanical Response}

The distribution of chain conformations fixes the mean-square
amplitude of every spontaneous deformation. Does it also tell us
how long the deformation persists or how readily an applied force
can produce it? A traveling bend on a ring illustrates why the
answers depend on how the chain moves between conformations.

\subsection{Probability Currents and Conformational Memory}

To isolate the effect of internal currents, we compare chains with
the same equal-time covariance $C$. We follow both a particular
deformation and the fluctuations of the overall coil size.
For a deformation $\mathbf X_l=l^\dagger\yy$, the weights $l(u)$
specify which segments we track. Opposite weights on two parts of
the chain, for example, measure their relative displacement.
We choose nonzero weights of finite mean square that sum to zero,
so a uniform translation makes no contribution. Over a time
$a=t/t_0$, a displacement relaxes according to $U(a)=e^{-Ma}$.
The correlation between segment positions at the two times is
$\Klag(a)=\langle\yy(\tau+a)\cdot\yy(\tau)^{\mathsf T}\rangle=U(a)C$.
The normalized autocorrelation of $\mathbf X_l$ and the normalized
connected autocorrelation of the instantaneous squared radius of
gyration are, respectively,
\[
 \rho_l(t)=\frac{l^\dagger\Klag(a)l}{l^\dagger Cl},\qquad
\rho_g(t)=\frac{\sum_{i,j}|\Klag_{ij}(a)|^2}{\tr C^2}.
\]
The second expression follows from Gaussian statistics.

We measure the memory of a linear deformation by its integrated autocorrelation time $\tau_l=\int_0^\infty\rho_l(t)\dd t$. The sign of the correlation matters. A bend traveling around a ring can move out of phase with its initial shape while its amplitude decays at the same rate as in the passive ring. Negative correlations then subtract from the integral, shortening $\tau_l$ even when the longest relaxation time is unchanged. For fluctuations of the squared radius of gyration we define
$\tau_g=\int_0^\infty\rho_g(t)\dd t$.

At fixed $C$, an internal current can shorten either correlation time but cannot lengthen it relative to reversible dynamics\cite{Duncan2016}. For a linear deformation, time integration gives $(l^\dagger Cl)\tau_l/t_0=\|M^{-\dagger}l\|^2$ (Sec.~S12). The two bounds in units of $t_0$ are
\[
\begin{aligned}
 \frac{\tau_l}{t_0}&\le\frac{\|Cl\|^2}{l^\dagger Cl}\le\cmax,\\
 \frac{\tau_g}{t_0}&\le\frac{\tr C^3}{2\tr C^2}\le\frac{\cmax}{2}.
\end{aligned}
\]
The middle expression in each line gives the correlation time
for the corresponding equilibrium chain. For a linear
deformation this value is retained precisely when the current
leaves the associated displacement pattern unaffected ($JCl=0$).
Mixing modes of equal variance preserves the memory of the size.
Section~S12 gives the equality conditions.

On the homogeneous ring, propagation transfers amplitude between the sine and cosine modes. This shortens the memory of the cosine projection but leaves the sum of the squared amplitudes unchanged. The entire size autocorrelation is therefore unchanged.
An equilibrium chain with the same distribution of shapes may
require a different interaction range or different reciprocal forces. Varying the physical drive generally
changes both $C$ and $J$, so the bounds do not require memory
to decrease monotonically with drive.

\subsection{Response to Impulsive and Steady Forces}

In equilibrium, spontaneous fluctuations tell us how readily the
chain deforms under a weak force. To test this relation, we
distribute a force density $f\psi(s/L)/L$ along the chain in one
spatial direction and measure the displacement
$x_\varphi=L\varphi^\dagger y$ along that direction. Here $y$ is
the corresponding component of $\yy$. The applied forces sum to zero, and the displacement
weights $\varphi$ exclude center-of-mass motion. The static compliance
$\chi_{\varphi\psi}(0)=\partial_f\langle x_\varphi\rangle|_{f=0}$
is the displacement per unit force after the chain reaches its
new steady state. The first index specifies the measured deformation
and the second the distribution of force along the chain.

We keep the interaction kernel fixed. The mean deformation
contributes to the mean-square tangent only at order $f^2$.
The self-consistent tension therefore remains unchanged to linear
order wherever it varies smoothly with the force (Sec.~S13).
In chain units a unit impulse produces a displacement that evolves according to $U(a)$. Its time integral gives the response to a steady load. Comparing the impulse response with the decay of spontaneous correlations gives
\begin{equation}\label{fdt}
\begin{aligned}
 -\partial_a \Klag(a)&=U(a)(I+J),\\
 \chi_{\varphi\psi}(0)&=\frac{L^2}{3\kb T}\,
      \varphi^\dagger M^{-1}\psi .
\end{aligned}
\end{equation}
For $J=0$, the impulse response equals the negative time
derivative of the displacement correlation in chain units. A force conjugate to the measured deformation then obeys
$\kb T\chi_{\psi\psi}(0)=\langle x_\psi^2\rangle$.
A current adds $U(a)J$ to the negative derivative of the correlation,
so the fluctuation amplitude alone generally fails to predict
the compliance.
We can also interchange where we pull and where we measure the
displacement. This exchange leaves every internal compliance
unchanged precisely when $W=0$ (Sec.~S13). Even then, an
imbalance $d\ne0$ can give a net force on the chain.

\subsection{Measuring Conformational Memory through Static Compliance}

A spontaneous increase in the end-to-end projection typically
involves displacements throughout the chain. A brief pull at the
two ends generally prepares a different shape. To reproduce the
relaxation of the spontaneous fluctuation, we need to know how
each segment moves when that fluctuation occurs.
For a dimensionless deformation $l^\dagger y=x$, average the
displacement of every segment over unforced configurations with
that value of $x$. Gaussian statistics give
\begin{equation}\label{shape}
\begin{aligned}
 \mathbb E[y\mid l^\dagger y=x]&=x\,\psi_l^{\rm cond},\\
 \psi_l^{\rm cond}&=\frac{Cl}{l^\dagger Cl},\qquad
 l^\dagger\psi_l^{\rm cond}=1 .
\end{aligned}
\end{equation}
Thus $\psi_l^{\rm cond}$ is the mean displacement profile per unit
fluctuation. The factors of $1/3$ for one spatial component cancel.
Because the local drag is uniform, a unit impulse in chain units distributed as
$\psi_l^{\rm cond}$ prepares precisely this mean shape. Its
subsequent relaxation reproduces the spontaneous autocorrelation,
\[
 l^\dagger U(t/t_0)\psi_l^{\rm cond}
 =\frac{l^\dagger U(t/t_0)Cl}{l^\dagger Cl}=\rho_l(t).
\]
The response to a steady force is the time integral of the impulse response. Using
$t_0\Theta/L^2=\zeta L$ in Eq.~\eqref{fdt}, we obtain
\begin{equation}\label{generalresponse}
 \boxed{\displaystyle \tau_l=\zeta L\,\chi_{l,\psi_l^{\rm cond}}(0).}
\end{equation}

The relevant compliance measures the displacement along $l$ when
the force follows the mean shape of the fluctuation. This form of the Gaussian response relation
survives in the presence of a probability current\cite{Villamaina2009}.
Exchanging the loading and observation profiles, or using $l$
for both, generally gives a different compliance. The argument applies to linear displacements. The squared radius of gyration is quadratic and was treated separately in Sec.~VI.A.

\paragraph{Principal modes of conformational fluctuations.}
The measurement simplifies for a principal mode of the
conformational fluctuations, $C\psi_i=c_i\psi_i$, with $\psi_i$ real
and normalized. The mean shape of a unit spontaneous fluctuation is then $\psi_i$ itself. We apply the force and measure the displacement along this same mode. The steady force can also excite other modes. Let $\tau_i=\tau_{\psi_i}$
and $\chi_i=\chi_{\psi_i\psi_i}(0)$. We obtain (Sec.~S13)
\begin{equation}\label{equalprobe}
\begin{aligned}
 \tau_i&=\zeta L\,\chi_i,\\
 \frac{\Theta\chi_i}{L^2 c_i}
 &=\frac{\tau_i}{t_0 c_i}
 \le1 .
\end{aligned}
\end{equation}
At fixed $c_i$, a current that couples this mode to others
($J\psi_i\ne0$) reduces its integrated autocorrelation time and static compliance by
the same fraction relative to reversible dynamics. The equilibrium
estimate based on the variance then overestimates the compliance.
For a superposition of principal modes the error can have either
sign (Sec.~S13).

\paragraph{A traveling deformation on a ring.}
For the cosine mode of wavenumber $q$ in Figure~\ref{fig2}, the spontaneous autocorrelation is $e^{-k_q a}\cos(\omega_q a)$. A steady cosine load shifts the displacement maximum along the contour. The cosine and sine amplitudes relative to the passive cosine amplitude are
\[
 \hat\chi_c=\frac{1}{1+\eta^2},\qquad
 \hat\chi_s=\frac{\eta}{1+\eta^2},\qquad
 \eta=\omega_q/k_q .
\]
At $|\omega_q|=k_q$, both the integrated correlation time and the
compliance measured in the cosine pattern fall to half their
passive values (Figure~\ref{fig4}). Both reductions arise from the shift of the deformation
along the contour. Neither the fluctuation variance nor the
exponential decay rate $k_q$ changes.

A cosine impulse initially displaces the cosine mode alone. By the time a steady cosine load is released, the sine mode is also displaced. The normalized cosine displacement after release is
$e^{-k_q a}[\cos(\omega_q a)-\eta\sin(\omega_q a)]$.
The extra sine term is absent after a cosine impulse and in the
spontaneous cosine autocorrelation.

\dia{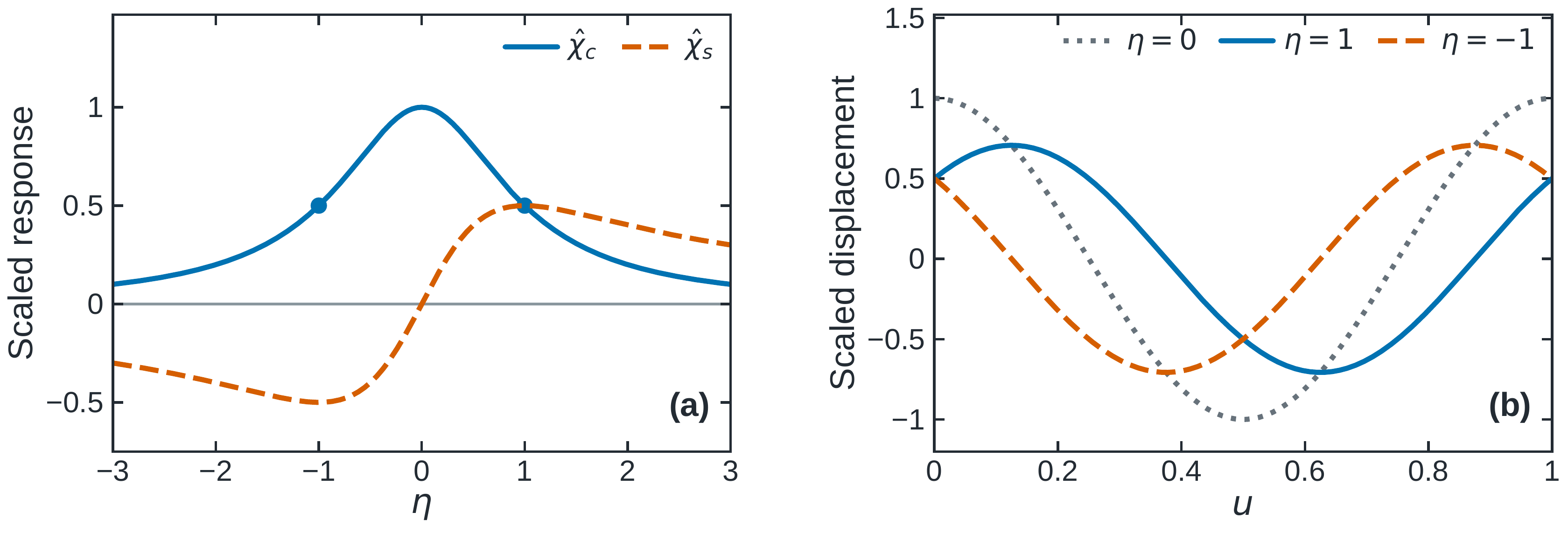}{\textbf{Conformational memory and mechanical response
of a homogeneous ring.}
(a) The normalized cosine compliance $\hat\chi_c$ and the integrated
correlation time divided by its passive value follow the same
curve. The dots mark $|\omega_q|=k_q$, where both ratios equal
$1/2$. The sine response $\hat\chi_s$ changes sign when the drive
is reversed.
(b) For $q=2\pi$, the displacement in units of the passive maximum
is $\hat\chi_c\cos(qu)+\hat\chi_s\sin(qu)$. Its maximum shifts by
$\arctan(\eta)/q$ along the reduced contour.}{fig4}

\subsection{Local Bending Rigidity and Whole-Chain Compliance}

Does a shorter orientational persistence length mean that the chain bends more readily? Equation~\eqref{loc} shows how local stretch affects the persistence length. A mechanical measurement at short separations probes the bending rigidity $\kappa$ directly (Table~\ref{orienttable}).
At two points separated by $x=L|v-u|$, we favor opposite changes
in the tangent components along a fixed direction $\mathbf e$.
The perturbation energy $-\mu Q_x$ couples to
$Q_x=\mathbf e\cdot[\ttt(v)-\ttt(u)]$. This measurement is
sensitive to local stretch as well as rotation. At short
separations, the bending compliance is
$\chi^{\rm b}_x\equiv\partial_\mu\langle Q_x\rangle|_{\mu=0}
=x/\kappa+o(x)$ (Sec.~S14).
The slope measures the same bending rigidity everywhere along
the chain, even where alignment decays more rapidly.

At the scale of the whole chain, the response of the two end
tangents also depends on tension. A drop in tension can make
the end tangents easier to deflect. Near equilibrium the
integrated orientational correlation and $\chi^{\rm b}_L$
can then increase together at fixed $\ree$ if $\Rgs$ is free
to vary (Sec.~S14).

\begin{table}[!htbp]
\centering\small
\caption{Orientational and mechanical measurements at fixed
$T$, $L$, $\kappa$, and end elasticity. Changes are relative to
the passive chain without additional interactions.}\label{orienttable}
\setlength{\tabcolsep}{3pt}
\begin{tabular}{@{}>{\raggedright\arraybackslash}p{.238\linewidth}
                  >{\raggedright\arraybackslash}p{.337\linewidth}
                  >{\raggedright\arraybackslash}p{.348\linewidth}@{}}
\toprule
Observable & Measurement & Effect of driving\\
\midrule
Bending fluctuations &
Initial slope of the mean-square tangent difference &
Unchanged at $3\kb T/\kappa$\\
\addlinespace
Local persistence $\ell_n(u)$ &
Inverse magnitude of the initial slope of the unit-tangent correlation &
Varies as $m(u)$ with fixed contour mean\\
\addlinespace
$\ell_{n,\rm av}$ &
Average the correlation before measuring the slope &
Decreases for nonuniform $m(u)$\\
\addlinespace
$\mathcal P_n$ &
Integrate the unit-tangent correlation along the chain &
Can rise or fall at fixed $\Rgs$ and $\ree$\\
\addlinespace
Bending rigidity &
Inverse initial slope of $\chi^{\rm b}_x$ versus $x$ &
Unchanged at $\kappa$\\
\bottomrule
\end{tabular}
\end{table}


\FloatBarrier
\section{From Internal Fluctuations to Translational Diffusion}

Can two chains diffuse at different rates if they have identical
conformational statistics and generate the same net force in every
conformation? The force variance is then the same, but the
force can persist longer in one chain than in the other. We relate
this memory to the internal deformations that drive translation
and show how to measure the resulting excess diffusion by pulling
different parts of the chain in opposite directions.

\subsection{Force Memory and Center-of-Mass Diffusion}

For a passive chain with uniform local friction, the forces between
segments cancel in pairs. The center of mass then diffuses with
$D_0=\kb T/(\zeta L)=L^2/(3t_0)$. Nonreciprocal interactions can
leave a net force $\Fa$ that fluctuates as the chain changes shape.
In an isotropic steady state this force has no preferred direction,
so the chain can diffuse faster without acquiring a mean drift.

Summing the imbalance of pair couplings across each cut in the backbone [Eq.~\eqref{cut}] gives
\[
 \frac{L^2}{\Theta^2}\langle|\Fa|^2\rangle
 =4\iint Q(u)\Tt(u,v)Q(v)\,\dd u\,\dd v .
\]
Thus the mean-square end-to-end distance, the mean-square radius
of gyration, and the net-force variance all sample the same
tangent correlations. Their weights are, respectively, uniform,
largest for interior pairs, and set by the imbalance of pair
forces [Eq.~\eqref{coil}]. For the short-range interaction in
Figure~\ref{fig3}c,d, the imbalance is confined to the chain ends,
yet $Q$ is constant throughout the interior. The net force thus
depends on the extension of a large part of the chain, even though
the interaction range is short (Sec.~S15).

Let $G_F(t)=\langle\Fa(t)\cdot\Fa(0)\rangle$. When $b\ne0$, the
net force is proportional to the deformation $b^\dagger\yy$.
Its integrated autocorrelation time is
$\tau_F=\int_0^\infty G_F(t)\dd t/G_F(0)$.
The thermal noise acting directly on the center of mass is
independent of this deformation. The long-time diffusivity $\D$
therefore follows from Eq.~\eqref{vel} (Sec.~S15),
\begin{equation}\label{green}
 \D-D_0=\frac{\langle|\Fa|^2\rangle\tau_F}{3(\zeta L)^2}.
\end{equation}
Over short times the force retains its direction, giving a
quadratic contribution to the mean-square displacement when
$G_F(t)$ is continuous and $G_F(0)>0$. Over long times, reversals
reduce the net displacement accumulated during a fluctuation.
The force correlation time includes these reversals because
negative correlations subtract from the time integral. The end-to-end vector generally samples a
different combination of modes and has a different correlation time.

At fixed force variance, halving $\tau_F$ halves the excess diffusivity $\D-D_0$. When $b=0$, no conformation generates a net force. Diffusion remains thermal at $D_0$ and $\tau_F$ is undefined.

The finite-range interaction of Figure~\ref{fig3}c,d illustrates how a chain can diffuse faster even as it contracts and its force loses memory more rapidly. At $h=0.2$ and $B=0.1$, raising $p$ from 10 to 20 increases the reduction in $\Rgs$ relative to the passive chain from $0.692\%$ to $2.408\%$. The force correlation time also decreases, yet $\D/D_0$ rises from $1.773$ to $3.5$ because the force variance nearly quadruples. These values come from the full steady state at each drive (Figure~S3 and Sec.~S15).

\subsection{How Individual Segments Contribute to Translation}

A brief thermal force on one segment deforms the chain. As the
deformation relaxes, the interaction forces can move the center
of mass further. The lasting displacement then depends on which
segment received the initial kick.

The weight $b(u)$ tells us how a segment displacement contributes to the instantaneous force. A second weight $w(u)$ tells us how much that displacement contributes to the subsequent motion of the center of mass, averaged over thermal fluctuations. Along one axis, the mean additional displacement of the center of mass as the initial deformation relaxes is $w^\dagger y$.

To find $w$, we add this expected displacement to the present position $c$. The weighted position $c+w^\dagger y$ then moves under thermal noise alone. This requires $M^\dagger w=b$\cite{Masuda2010,Apaza2026}. Since internal displacements
have finite stationary variance, this weighted position and the
center of mass have the same long-time diffusivity (Sec.~S15).

Segment $u$ contributes its thermal noise with weight $1+w(u)$.
These weights average to one, whereas their squares determine
the diffusivity. Applying the correlation-time relation of Sec.~VI.A to the net force ($l=b$) gives
\begin{equation}\label{unify}
\begin{aligned}
 \Ef\equiv\frac{\D}{D_0}-1
 &=\int_0^1[1+w(u)]^2\dd u-1=\|w\|^2\\
 &=(b^\dagger Cb)\frac{\tau_F}{t_0}.
\end{aligned}
\end{equation}
The last line requires $b\ne0$. Nonuniform weights always
enhance diffusion. For stable internal dynamics, this occurs
precisely when $b\ne0$, so that some conformations generate a
net force.
For an open chain with a strict cutoff $0<h\le1/2$ (Sec.~III.C),
this requires $W\ne0$ and hence an internal current $J\ne0$.
A current alone does not guarantee faster diffusion. The couplings
in Figure~\ref{fig3}b can reverse the size response twice while
leaving diffusion thermal.

\subsection{How Chain Shape Predicts Force and Displacement}

What does the chain look like when it generates a given force?
Which features of that shape predict its subsequent displacement? For $b\ne0$, we compare two profiles along the contour
(Figure~\ref{fig5}).

\paragraph{Mean shape at a given force.}
Average the conformation at a given dimensionless net force $\vv$.
With $z=Cb$ and $V_b=b^\dagger Cb=(L/\Theta)^2G_F(0)$,
Eq.~\eqref{shape} gives
$\mathbb E[\yy(u)\mid\vv]=[z(u)/V_b]\vv$.
Averaged over the force distribution, these mean shapes account
for a fraction $f_b$ of the coil variance. Their contribution to
$\Rgs$ is $R_F^2$, with
\[
\begin{aligned}
 R_F^2&=\frac{\int_0^1
 \langle[\rr(Lu)-\rr_{\cm}]\cdot\Fa\rangle^2\dd u}
 {\langle|\Fa|^2\rangle},\\
 f_b&=\frac{R_F^2}{\Rgs}=\frac{\|z\|^2}{V_b\tr C}.
\end{aligned}
\]
The remaining Gaussian fluctuations are independent of the force, so $0<f_b\le1$. This fraction measures displacement variance, irrespective of how many segments contribute. A short-wavelength distortion extending along the entire chain can account for little of the coil variance.

\paragraph{Motion predicted by the initial shape.}
Starting from the same conformation and averaging over thermal
histories gives a finite mean displacement at long times,
\[
 \lim_{a\to\infty}
 \mathbb E[\cc(a)-\cc(0)\mid\yy(0)]=w^\dagger\yy(0).
\]
The two profiles in Figure~\ref{fig5}a thus answer different questions. The mean displacement of each segment per unit net force is given by $z$ times $1/V_b$. The weights $w$ tell us how much each segment's initial displacement contributes to the subsequent translation of the chain. In the absence of an internal current, $w=z$.

In the example of Sec.~\ref{sec:localized}, the additional forces act only in the middle of the chain. They couple a deformation that generates a net force to one that produces none on its own. Increasing the coupling strength $\Omega$ leaves the mean shape at a given force unchanged but alters how that shape relaxes. Consequently, $z$ stays fixed while $w$ changes.

To isolate the effect of irreversible internal motion, we compare $\tau_F$ with its value at the same $C$ and $b$ in the absence of an internal current. We denote the fraction retained by $\eta_b$. Since $z=CM^\dagger w=(I-J)w$ and $Jw$ is perpendicular to $w$, we obtain
\[
 \eta_b=\frac{\|w\|^2}{\|z\|^2}
 =\frac{\|w\|^2}{\|w\|^2+\|Jw\|^2}
 =\cos^2\angle(z,w).
\]
At fixed $C$ and $b$, a smaller overlap of the two contour
profiles means a smaller mean displacement along the initial
force. The force correlation time retains its reversible value if and only if $JCb=0$.

\dia{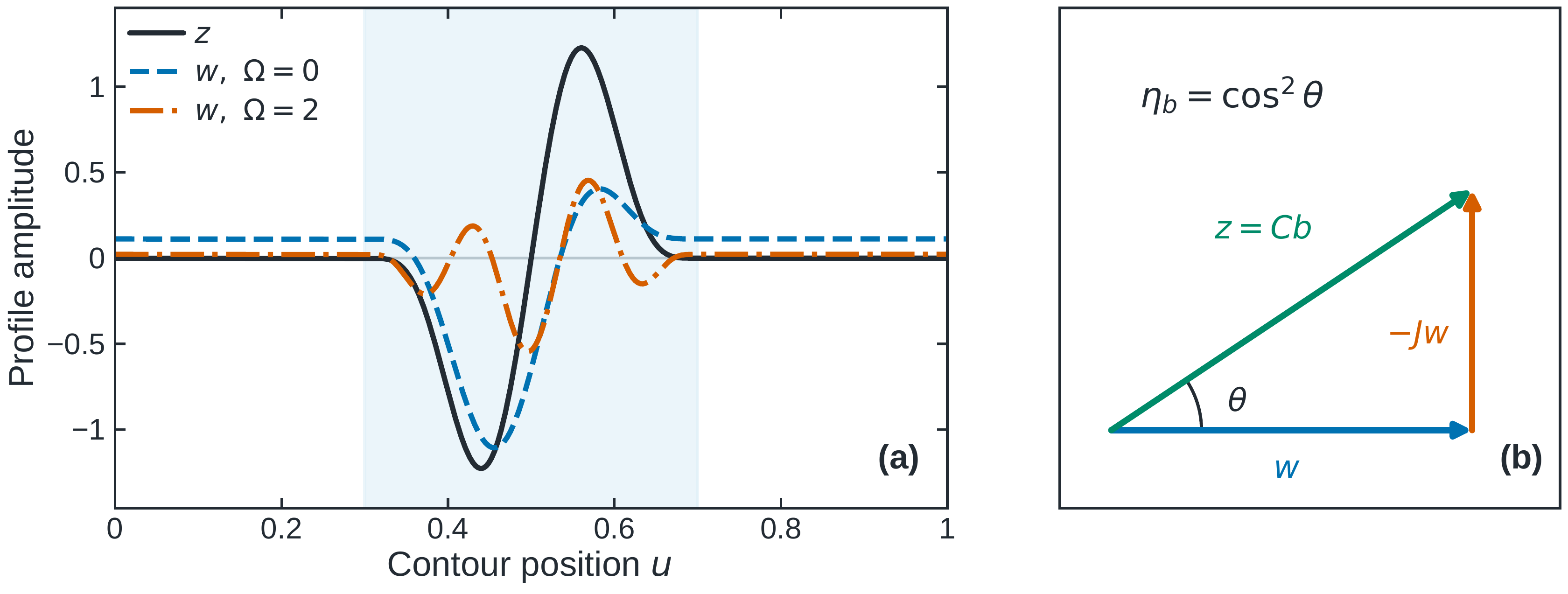}{\textbf{Chain shape, net force, and subsequent displacement.}
(a) In the example of Sec.~\ref{sec:localized}, $\Omega$ controls
the coupling of the deformation associated with the force to a
second deformation. The profile $z=Cb$ stays fixed, while the
weights $w$ that predict the subsequent displacement change.
Shading marks the region of interaction.
(b) The angle $\theta$ compares the contour profiles using the
inner product $\int_0^1z(u)w(u)\dd u$. The component $z-w=-Jw$
is perpendicular to $w$. The fraction of reversible force memory
retained is $\cos^2\theta$.}{fig5}

\FloatBarrier
Combining the force variance with the two factors $f_b$ and $\eta_b$
gives
\begin{equation}\label{transport}
\begin{aligned}
 \Ef&=\frac{\langle|\Fa|^2\rangle\Rgs}{(3\kb T)^2}\,
       f_b\eta_b,\\
 3D_0\tau_F&=R_F^2\eta_b\le R_F^2\le\Rgs .
\end{aligned}
\end{equation}
At fixed force variance, size, temperature, and friction, the excess diffusivity is proportional to $f_b\eta_b$. The fraction $f_b$ tells us how much of the coil variance is associated with the force. This part of the variance sets the force correlation time $R_F^2/(3D_0)$ in the absence of an internal current. The fraction $\eta_b$ tells us how much of that time survives when the internal motion is irreversible. Even a large coil can diffuse nearly thermally if the force samples little of its variance or rapidly loses its initial direction.

This comparison holds the conformational statistics and the force weights fixed. The reference dynamics may require a different interaction range. For example, with a strict cutoff at half the contour length, an open chain with $b\ne0$ necessarily carries an internal current (Sec.~III.C).

For the deformation that generates the force ($l=b$), the
mean displacement profile in Eq.~\eqref{shape} is $z/V_b$ per
unit fluctuation. The compliance relation in
Eq.~\eqref{generalresponse} then gives
$\tau_F=(\zeta L/V_b)\chi_{b,z}(0)$ and hence
$\Ef=(\Theta/L^2)\chi_{b,z}(0)$.
The measured deformation along $b$ is proportional to the net
interaction force. Its response is therefore visible in the
motion of the center of mass.

\subsection{Excess Diffusion and the Response to Opposing Forces}

Equal and opposite pulls can translate the chain. Although the
applied forces sum to zero, they deform the chain and can thereby
bias the net force generated by the nonreciprocal interactions.
A uniformly distributed force translates the chain without
changing its mean shape. The corresponding mobility is $\mu_0=1/(\zeta L)$.
For a balanced force density $f\psi(s/L)/L$ with
$\int_0^1\psi(u)\dd u=0$, define the response along the loading axis
by $\mu_\psi=\partial_f\langle\dot r_{\cm}\rangle|_{f=0}$.
When the chain tension adjusts smoothly under weak loading,
the resulting drift obeys
$\mu_\psi/\mu_0=b^\dagger M^{-1}\psi=\langle w,\psi\rangle$.
The same segment weights $w$ that govern diffusion thus determine
which balanced loads produce translation. If the contributions of the applied forces cancel
after weighting by $w(u)$, the chain has no drift to linear order.

\paragraph{Applying forces that follow a spontaneous deformation.}

To probe the fluctuations that drive diffusion, we apply forces with the profile $\psi=z=Cb$. This choice weights each segment according to the correlation of its displacement with the net force. The load biases the chain toward conformations that generate a net force along the loading axis. We can measure the resulting change in the mean interaction force either through the steady deformation along $b$ or through the drift of the center of mass. Since $\langle w,z\rangle=\|w\|^2$ (Figure~\ref{fig5}b), either response determines the excess diffusivity for $b\ne0$,
\begin{equation}\label{oneprobe}
 \boxed{\displaystyle
 \frac{\D}{D_0}-1
 =V_b\frac{\tau_F}{t_0}
 =\frac{\Theta}{L^2}\chi_{b,z}(0)
 =\frac{\mu_z}{\mu_0}.}
\end{equation}
Uniform pulling gives the thermal contribution $\kb T\mu_0=D_0$. The balanced load with profile $z$ gives $\kb T\mu_z=\D-D_0$. This equality requires the amplitude prescribed by $Cb$. Rescaling the loading pattern rescales the measured mobility.

In principle $z$ can be inferred from unforced trajectories.
The initial slope $A_x(u)$ of the correlation between a segment's
initial position relative to the center of mass and the subsequent
center-of-mass displacement is $3D_0z(u)$ (Sec.~S15). This requires
spatial resolution along the contour and short times within the
overdamped regime. As for the internal response, the applied
load must leave the interactions and noise unchanged.
If $z$ is unknown, several orthogonal loads can still give a lower bound on the excess diffusivity (Sec.~S17).

\subsection{Different Diffusivities at Identical Conformational Statistics}\label{sec:localized}

To isolate the effect of force memory on diffusion, we vary the forces
between segments within an interior portion of the chain. The
changes cancel in the sum over all segments, so every conformation
produces the same net force as before. We vary both the reciprocal
and nonreciprocal interactions to preserve the full conformational distribution of the passive open chain, $C=C_0$. This compensation is essential because the passive open chain has distinct mode variances within each Cartesian direction
(Sec.~\ref{sec:preserve}). The force variance and $f_b$ are then fixed. Any change in diffusivity comes from a change in the force correlation time.

In Figures~\ref{fig5} and \ref{fig6}, the additional interactions are confined
to $0.3\le u,v\le0.7$.

One interaction, of strength $a_{\rm ex}$, sets the net force and
also drives an internal current. The mean deformation associated
with the force has the normalized shape $v(u)=(Cb)(u)/\|Cb\|$.
A second interaction of relative strength $\Omega$ couples this deformation to another pattern without changing the net force. At $\Omega=0$ the first interaction still drives an internal current, with $\eta_b=0.556$ for the parameters of Figure~\ref{fig6} (Sec.~S16).
We measure time in units of $t_0/k_v$, where
$k_v=\langle v,M_0v\rangle$ is the passive stiffness of the first
pattern (Sec.~S16).

Varying $\Omega$ changes neither the force variance
$G_F(0)=(\Theta/L)^2 b^\dagger Cb$ nor the initial slope
$G_F'(0^+)=-\Theta^2\|b\|^2/(L^2t_0)$ of the force autocorrelation.
The difference emerges as the initial deformation relaxes (Figure~\ref{fig6}b,c). All three force correlations eventually become negative, although only the curve for $\Omega=2$ crosses zero within the time window of Figure~\ref{fig6}b. As $\Omega$ increases from 0 to 2, the force loses memory mainly because the positive part of the correlation has less area. The negative part also shrinks, partly offsetting this loss (Sec.~S16).

\dia{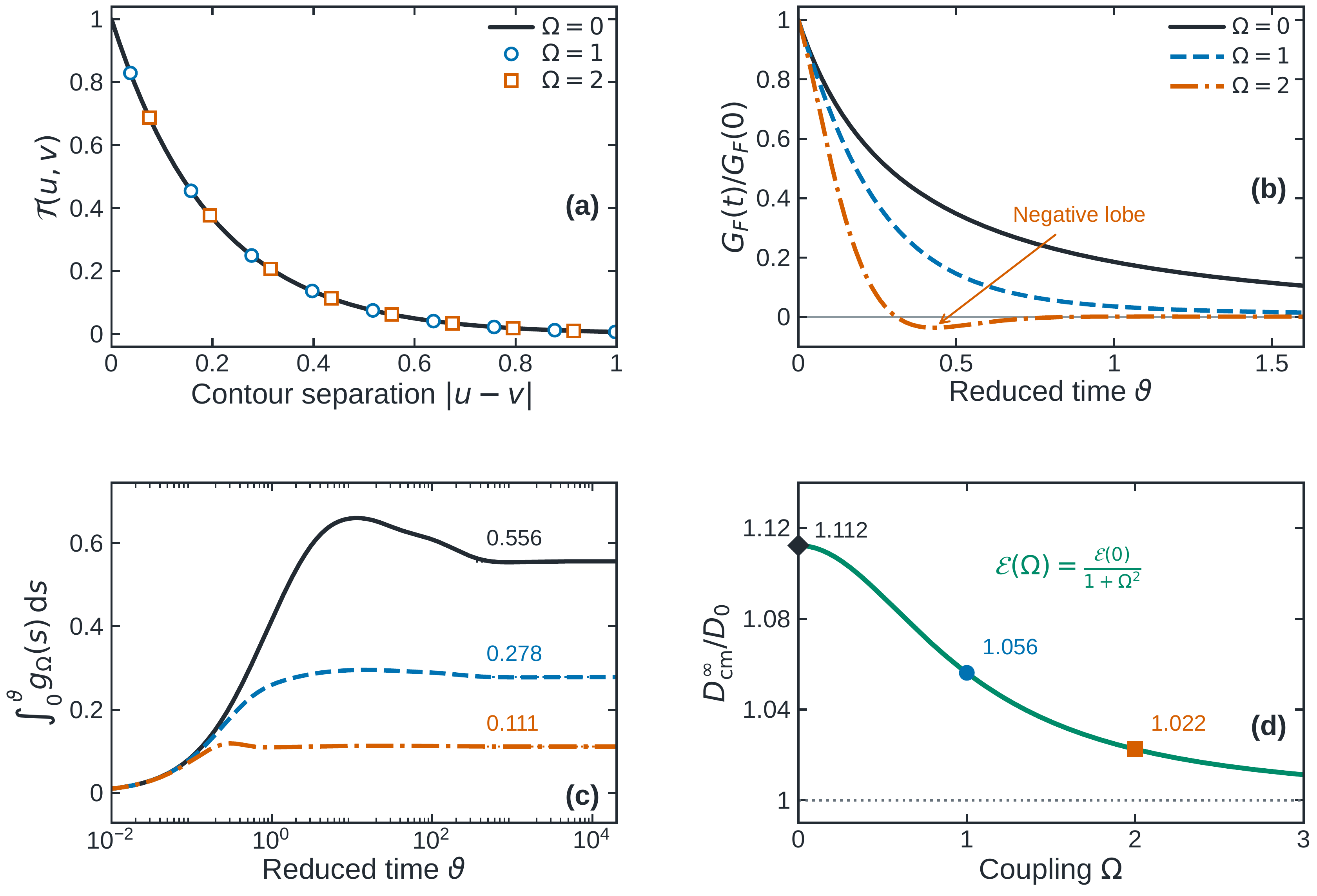}{\textbf{Force memory and diffusion for chains with
identical conformational statistics.}
(a) Tangent covariance for three values of $\Omega$ at $B=0.1$.
(b) Normalized force autocorrelation
$g_\Omega(\vartheta)=G_F(t)/G_F(0)$ at early times.
(c) For this family the integral of $g_\Omega$ over reduced time
approaches $\eta_b$. Each negative lobe lowers the running integral.
(d) Long-time diffusivity including thermal diffusion. The indicated
ratio refers to the excess alone. The force-generating coupling
is fixed at $a_{\rm ex}=1$ (Sec.~S16).}{fig6}

As $|\Omega|$ increases, the weights $w$ become less closely aligned with $z$ (Figure~\ref{fig5}). At a given initial force, the mean long-time displacement along that force decreases. For this family (Sec.~S16),
\[
 \frac{\tau_F(\Omega)}{\tau_F(0)}
 =\frac{\Ef(\Omega)}{\Ef(0)}
 =\frac{\eta_b(\Omega)}{\eta_b(0)}
 =\frac{1}{1+\Omega^2}.
\]
Only $0.068\%$ of the coil variance is associated with the net force. Increasing the coupling from $\Omega=0$ to $\Omega=1$ halves both the integrated force correlation time and the excess diffusivity. The total diffusivity $\D/D_0$ falls from $1.112$ to $1.056$ (Figure~\ref{fig6}d).
The dependence on $\Omega$ is specific to this example, whereas
Eq.~\eqref{transport} holds for any stable kernel in the model
with $b\ne0$.

\FloatBarrier
The coupled deformations displace the two ends equally, so equal and opposite end forces do no work on them. The chain has the same linear tensile
compliance as the passive chain, $\Theta\chi_e/L^2=0.321$, at
$\Omega=0,1,2$ in Figure~\ref{fig6}. Here $\chi_e$ is the change
in the mean end-to-end projection per unit end force. Section~S16
derives the end response and verifies numerically that the
tension adjusts smoothly at these couplings. The distributed
load $Cb$ acts directly on the interior
deformation and distinguishes the chains through their drift.

\section{Discussion and Conclusions}

Nonreciprocal interactions can change the order in which a polymer visits its conformations and allow spontaneous changes in shape to move its center of mass.
The two effects can occur separately.
Even when the forces between two segments fail to cancel, contributions from different pairs can sum to zero in every conformation.
The chain then diffuses at the thermal rate, although antisymmetric coupling between internal modes can sustain a probability current in the space of conformations.
When a net force remains, it fluctuates as the chain changes shape.
In an isotropic solution, these fluctuations can enhance diffusion without producing a mean drift, even with the same thermal noise and uniform local friction as in the passive chain.

On a homogeneous ring, a bend can travel in a preferred direction while remaining equally likely to occur anywhere along the contour~\cite{PhilippsRing2022}.
The sine and cosine modes of a given wavelength have the same stiffness.
Propagation changes the phase of the wave without changing its elastic energy, so the ring can retain its equilibrium distribution of shapes.
Free ends break this symmetry.
In the passive open chain considered here, the elastic modes within each Cartesian direction have distinct stiffnesses.
Adding a nonzero antisymmetric interaction alone then changes the conformational distribution.
Preserving that distribution while changing the dynamics requires a compensating change in reciprocal forces.

Whether the open chain swells or contracts depends on which wavelengths gain or lose fluctuations.
Consider two elastic modes coupled by an antisymmetric interaction that generates no net force.
At the passive tension, the softer mode loses more displacement variance than the stiffer mode gains, reducing the mean-square radius of gyration.
If the pair also loses tangent variance, the tension falls and fluctuations throughout the chain help restore the mean-square tangent.
At equal tangent variance, longer waves produce larger displacements.
For the fixed $(2,3)$ interaction at weak drive (Figure~\ref{fig3}b), increasing the bending rigidity initially favors recovery at long wavelengths, turning contraction into swelling relative to a passive chain of the same rigidity.
Rigidity also changes the shapes of the elastic modes.
At higher rigidity, the same interaction couples the slowest mode more strongly to faster modes.
The resulting loss of large-scale fluctuations slightly outweighs the recovery, and the chain contracts again.

Irreversible motion can also shorten conformational memory without changing the amplitude of the fluctuations.
As a bend travels around the ring, it loses overlap with its initial shape even though its amplitude decays at the passive rate.
Propagation also shifts the response to a steady force away from the loading pattern (Figure~\ref{fig4}).
The integrated correlation time and the compliance measured along that pattern therefore decrease together.
For a general linear deformation, the choice of load matters.
When the end-to-end projection increases spontaneously, segments throughout the chain typically move.
A brief pull on the ends alone generally prepares a different shape.
With uniform local friction, a distributed impulse can reproduce the mean shape per unit fluctuation.
Its relaxation then follows the normalized autocorrelation, and integrating the impulse response gives the static compliance [Eq.~\eqref{generalresponse}].
For a normalized principal mode of the conformational covariance, the loading and observation profiles coincide.
The relation $\tau_i=\zeta L\chi_i$ holds even when the mode variance no longer predicts the compliance.

When internal forces drive translation, the imbalance of pair forces selects the deformation whose memory matters for diffusion.
The excess diffusivity is proportional to the variance of the net force times its integrated autocorrelation time.
Irreversible coupling can transfer amplitude from the deformation that generates the force to one that produces none on its own (Figure~\ref{fig5}).
The chain then travels a shorter distance on average along the initial force.
At fixed conformational statistics and fixed net force in every conformation, the force correlation time cannot exceed its value for reversible internal dynamics [Eq.~\eqref{transport}].
Thus the imbalance of pair forces can enhance diffusion, while internal probability currents can limit the enhancement.
Stronger driving can still accelerate diffusion if the force variance increases sufficiently to offset the loss of memory.

Pulling on the ends can miss precisely the deformations that drive translation.
In Figure~\ref{fig6}, the two coupled deformations displace both ends equally, so opposing end forces do no work on either.
Increasing the coupling from $\Omega=0$ to $\Omega=1$ halves the excess diffusivity while leaving the conformational distribution, linear tensile compliance, and net force in every conformation unchanged.
A load with profile $Cb$ weights each segment according to the correlation of its displacement with the spontaneous net force.
Although the applied forces sum to zero, the resulting drift measures the excess diffusivity [Eq.~\eqref{oneprobe}].
For the stable Gaussian chains considered here, this relation requires smooth tension adjustment and unchanged interactions and noise under weak loading.
Predicting transport thus requires knowing which conformational fluctuations generate a net force and how long that force remains correlated.

In summary, the spatial redistribution of conformational fluctuations governs changes in polymer size, while their temporal evolution determines conformational memory and mechanical response. When internal forces drive translation, the fluctuations that generate a net force acquire a further role in polymer transport. Identifying these fluctuations and determining how long they remain correlated provides a common physical basis for relating polymer conformation, mechanical response, and diffusion away from equilibrium.

\section*{Supporting Information}

Derivations of the conformational statistics, the tension adjustment, and the relations between relaxation, compliance, and diffusion. Elastic modes of the open chain and ring, numerical convergence checks, and tests of the end response at finite coupling. Figures~S1--S3 show the contributions to the size reversals, changes in alignment at fixed size to first order, and the effects of force variance and correlation time on diffusion.

\begin{acknowledgments}
This work was supported by the National Natural Science Foundation of China (Grant No. 22573069).
\end{acknowledgments}

\section*{Data Availability}
The data supporting the findings of this study are available from the corresponding author upon request.

\par\small\doublespacing
\phantomsection\pdfbookmark[1]{References}{refs}

\end{document}